\documentclass[prb,twocolumn,superscriptaddress,amsmath,amssymb,floatfix]{revtex4-2}
\usepackage{graphicx}
\usepackage{bm}
\usepackage{booktabs}
\usepackage[colorlinks=true,linkcolor=blue,citecolor=blue,urlcolor=blue]{hyperref}
\newcommand{\kB}{k}
\newcommand{\Lc}{L_{\rm c}}

\begin{document}

\title{Explicitly correlated Gaussian approach to the one-dimensional hydrogen chain: pairing, correlation, and the crossover from free-electron-like to Mott-like behavior}

\author{Paul Spang}
\affiliation{Department of Physics and Astronomy, Vanderbilt University, Nashville, Tennessee 37235, USA}
\affiliation{Department of Physics, Grinnell College, Grinnell, Iowa 50112, USA}
\author{K\'alm\'an Varga}
\email{kalman.varga@vanderbilt.edu (corresponding author)}
\affiliation{Department of Physics and Astronomy, Vanderbilt University, Nashville, Tennessee 37235, USA}

\date{\today}

\begin{abstract}
We extend explicitly correlated Gaussian methods to periodic Coulomb systems and
apply them to the one-dimensional hydrogen chain, where electron correlation,
lattice dimerization, and insulating behavior compete. We identify and
analytically explain a substantial finite-size error arising from artificial
correlations between periodic images, demonstrating its impact on predicted
binding and equilibrium structure. The chain favors Peierls dimerization, but
under compression the pairing energy becomes comparable to proton zero-point
energies, revealing the importance of quantum nuclear motion. The equally spaced
chain evolves from free-electron-like to strongly correlated Mott--Heisenberg
behavior, while the paired chain retains predominantly band-insulating
character. Strikingly, small periodic cells appear metallic even where
larger-system calculations find the chain insulating. Our results establish a high-accuracy approach to
correlated periodic systems and expose fundamental limitations of small-cell
descriptions of electronic and structural properties.
\end{abstract}

\maketitle

\section{Introduction}
The linear chain of hydrogen atoms is the simplest extended system with
strong electron correlation, and it has become a benchmark for many-body
methods of solid-state physics and quantum chemistry~\cite{Hachmann2006,Sinitskiy2010,PhysRevB.84.245117,PhysRevX.7.031059,Motta2020,Jiang2025}.
Depending on the lattice constant it is a weakly correlated metal or a
strongly correlated Mott--Heisenberg system~\cite{Sinitskiy2010,PhysRevB.84.245117,Motta2020},
the latter being the regime described at half filling by the one-band Hubbard
model~\cite{LiebWu1968}; the equally spaced chain is
unstable towards pairing of the protons (Peierls dimerization)~\cite{Peierls1955,Motta2020}, and the
interplay of these effects makes the chain a demanding test of how well a
method handles electron correlation, finite-size effects and the metal--insulator
crossover. The methods used for extended systems---quantum Monte
Carlo~\cite{Foulkes2001,PhysRevB.84.245117}, auxiliary-field quantum Monte
Carlo~\cite{ZhangKrakauer2003,Jiang2025} and the density-matrix renormalization
group~\cite{White1992,Hachmann2006}---each involve their own approximations, and
periodic reference energies free of fixed-node and statistical errors are
valuable benchmarks for them; providing such benchmarks with explicitly
correlated Gaussians is a main motivation of this work.

Explicitly correlated Gaussians (ECGs), introduced by Boys and Singer in
1960~\cite{boys60,singer60}, are among the most accurate basis functions of
atomic and molecular physics; comprehensive reviews are given in
Refs.~\cite{cr200419d,B211193D,RevModPhys.85.693}. Their exponent is a quadratic
form in the particle coordinates, so all Hamiltonian matrix elements are
analytic and their algebraic form does not depend on the number of particles.
Together with variational optimization of the nonlinear parameters, either
deterministic~\cite{kozlowski92b,komasa95,bubin10a,tung11a,sharkey11c,bubin2008}
or by the stochastic variational method
(SVM)~\cite{varga95,suzuki98a,varga_1998}, this has made ECGs a benchmark
tool for electron correlation~\cite{lin83a}, relativistic and QED
corrections~\cite{PhysRevA.84.012509,cencek96a,PhysRevA.92.012513}, chemical
bonding~\cite{richard94a,strasburger99a,cencek00a} and the coupled motion of
electrons and nuclei beyond the Born--Oppenheimer
approximation~\cite{stanke07d,bubin07b,pachucki09a,holka11a}. A striking example
is the dissociation energy of H$_2$, for which ECG theory~\cite{PhysRevLett.122.103003}
and experiment~\cite{PhysRevLett.122.103002} agree to about 1~MHz. Atoms and
molecules with up to six electrons are now treated with thousands of
functions---H$_3^+$~\cite{ctx19577663200003276}, Be~\cite{PhysRevA.100.032504},
B~\cite{PhysRevLett.118.043001} and C$^+$ with up to 16000
functions~\cite{PhysRevA.102.062825}---and the same machinery has been applied
to Efimov physics~\cite{PhysRevLett.113.213201}, hyperfine
structure~\cite{PhysRevLett.111.243001,PhysRevA.89.032510}, cold Fermi
gases~\cite{PhysRevA.92.013608}, nuclear cluster
models~\cite{suzuki2008,PhysRevC.89.064303,PhysRevC.100.024334,10.1093/ptep/pts015,AoyamaS2012FSwa},
and scattering through the confined variational
method~\cite{PhysRevLett.101.123201,PhysRevA.78.042705,PhysRevA.103.052803}.
States of nonzero angular momentum are described either with shifted
Gaussian centres~\cite{PhysRevA.102.022803,doi:10.1063/1.5050462,doi:10.1063/1.5009465}
or with polynomial prefactors, including the global-vector
representation~\cite{varga95,suzuki98a,4731696} and general products of
single-particle coordinates~\cite{doi:10.1063/1.4948708,ZaklamaTimothy2020MEoO},
and complex parameters extend the basis to resonances and time
dependence~\cite{bubin06b,PhysRevA.95.062509,BUBIN2016122}.

The main aim of this paper is to carry the accuracy of ECGs from
molecules to extended systems. Periodic systems have hardly been addressed with
ECGs. The only
earlier periodic application treated a two-component Fermi gas with a contact
interaction in a box~\cite{PhysRevA.87.063609}; electrons and nuclei interacting
through the long-range Coulomb potential require lattice sums that are only
conditionally convergent. The matrix elements of periodized shifted ECGs,
including Ewald and neutral-cell treatments of the Coulomb interaction, are
derived in our previous work~\cite{Varga_pergauss}, where the method is validated on
the two-electron cell of the hydrogen chain against the finite-chain
benchmarks of Refs.~\cite{PhysRevX.7.031059,PhysRevB.84.245117}. Applying ECGs to
larger periodic cells in addition requires Bloch sums with a twist, a
closed-form treatment of the Coulomb lattice sum suited to many electrons,
and an efficient way to optimize tens of thousands of nonlinear parameters.
In this paper we develop these ingredients and apply them to the hydrogen
chain with two, four and six electrons in the simulation cell.

The main physical findings are the following. (i) In the Born--Oppenheimer
picture the equally spaced chain is unstable against pairing at all lattice
constants studied, down to $L=3.0$~bohr; without external pressure it falls
apart into H$_2$ molecules. (ii) In the compressed chain the pairing barrier is
comparable to the zero-point energy of the protons, so quantum proton motion
cannot be neglected there, with a sizeable isotope effect. All previous
calculations of the chain, and the electronic-structure calculations of this
work, treat the protons as classical point charges; this result is a warning
that such models are incomplete for the compressed chain. (iii) On stretching,
the equally spaced chain crosses over smoothly from free-electron-like
behavior to antiferromagnetic, Mott--Heisenberg correlations: the
nearest-neighbour spin correlation grows, the Fermi step of the momentum
distribution washes out, the natural occupations become fractional, and the
lowest state at the Brillouin-zone centre changes from a high-spin (triplet)
open shell to an antiferromagnetic singlet. (iv) The paired chain,
in contrast, has predominantly Peierls (band-insulating) character: it is made of
valence-bond singlets, with nearly
idempotent natural occupations and a Peierls gap in its excitation spectrum.

Besides these physical results, the calculations provide three numerical
results that bear on periodic many-body calculations in general. First, the smallest cell (one H$_2$ unit)
contains a finite-size artefact that is easy to overlook: the electrons in
neighbouring cells are images of the same two electrons, so the interaction of
each electron with the images of its partner, and the correlation it induces,
are unphysical. (The interaction of an electron with its own images is a
configuration-independent constant, as in any periodic Hamiltonian; the
artefact is the standard many-body finite-size error of periodic
simulations~\cite{Fraser1996,Williamson1997,Kent1999,Chiesa2006,Drummond2008,Kwee2008}, in an extreme form.) We isolate this error exactly, by evaluating identical basis
functions in two-, four- and six-electron cells, and show that it lowers the
energy by $0.33/L^3$ per atom for separated molecules, a coefficient we derive
from the dipole fluctuations of the isolated molecule, and by 3--7~mHa per
atom for the equally spaced chain. Second, removing it changes the physics
quantitatively: the equilibrium lattice constant shrinks by 0.14~bohr and the
pairing instability becomes stronger. Third, the cell-size scaling of the
twist dependence of the energy, the charge stiffness, Resta's localization
measure~\cite{Resta1998,Resta1999} and many-body excited states at fixed twist characterize the response
of a small periodic cell. They separate the correlation-induced splitting of the
Fermi-level states from the Peierls gap of the paired chain, but they also show
that a four-atom cell responds like free electrons well inside the regime that
larger-system calculations identify as insulating: small-cell observables can
appear metallic when the correlation length exceeds the cell.

The optimization of the nonlinear parameters is the central practical problem
of the ECG approach. The stochastic variational method~\cite{varga95,suzuki98a}
selects each new basis function from random candidates by the exact energy of
the enlarged basis; for periodic cells with up to $8\times10^4$ parameters we
combine it with analytic gradients and with machine-learning (ML) elements.
The ML elements are new in this work and, to our knowledge, have not been used
before to optimize ECG bases. Proposal distributions are learned from the functions already selected,
optimized functions of smaller cells are transferred as candidates to larger
ones, and candidates are pre-screened with a cheap low-fidelity energy before
the exact evaluation. The ML components only decide which candidates are tried
and how quickly they are assessed; every function is accepted on the exact
variational energy, so the result remains a variational upper bound for the
cell Hamiltonian. Transfer from
the four- and two-electron cells increases the energy gained per added function in
the six-electron cell two- to 2.6-fold, and screening, together with a faster
evaluation of the lattice sums, makes each growth step 1.5 to 4 times cheaper
without changing the energy, whereas for the local optimization exact
gradients with the limited-memory Broyden--Fletcher--Goldfarb--Shanno (L-BFGS)
quasi-Newton method~\cite{Nocedal1980,LiuNocedal1989} outperform the Adam
optimizer of neural-network training~\cite{KingmaBa2015}.

Section~\ref{sec:method} describes the method, Sec.~\ref{sec:opt} the
optimization strategy, and Sec.~\ref{sec:results} the results. Technical
details, validation tests and further data are given in the Supplemental
Material (SM).

\section{Method}\label{sec:method}
\subsection{Model}
Protons of charge $+1$ are fixed on the $x$ axis with $N_p$ protons per
cell of length $\Lc$; $N_e=N_p$ electrons per cell move in three dimensions
(Hartree atomic units are used throughout). The equally spaced chain has
lattice constant $a=\Lc/N_p$; we label geometries by $L=2a$, the length of the
smallest (two-proton) cell, and for paired chains by the intra-pair
distance $d$ (inter-pair distance $L-d$). Cells with $N_e=2$, 4 and 6
(lengths $\Lc=L$, $2L$, $3L$) are referred to as 2e, 4e and 6e cells.

We use only cells with an even number of protons. A cell with one or three
protons cannot describe the dimerized (paired) chain, whose unit cell contains
two protons. A cell with an odd number of electrons also cannot have a total-spin
singlet ground state, whereas the ground state of the chain is a singlet; with an
even number of electrons the cell can be a singlet and contain the
antiferromagnetic correlations between neighbouring atoms explicitly. Finally, in
a one-proton cell the single electron interacts only with its own images, so
there is no electron correlation within the cell at all.

The protons are at $\mathbf R_A=X_A\hat x$, $A=1,\dots,N_p$, and the electrons at
$\mathbf r_i\in\mathbb R^3$, $i=1,\dots,N_e$, with the periodic images
$\mathbf R_A+n\Lc\hat x$ and $\mathbf r_i+n\Lc\hat x$ ($n\in\mathbb Z$). The Hamiltonian
per cell is the standard periodic many-body Hamiltonian~\cite{Fraser1996,Drummond2008} (SM,
Sec.~S1)
\begin{align}
H&=-\frac12\sum_{i=1}^{N_e}\nabla_i^2+V_{ee}+V_{ep}+V_{pp},\label{eq:ham}\\
V_{ee}&=\frac12\sum_{n\in\mathbb Z}{\sum_{i,j}}'\frac1{|\mathbf r_i-\mathbf r_j-n\Lc\hat x|},\nonumber\\
V_{ep}&=-\sum_{n\in\mathbb Z}\sum_{i,A}\frac1{|\mathbf r_i-\mathbf R_A-n\Lc\hat x|},\nonumber\\
V_{pp}&=\frac12\sum_{n\in\mathbb Z}{\sum_{A,B}}'\frac1{|\mathbf R_A-\mathbf R_B-n\Lc\hat x|},\nonumber
\end{align}
where the prime excludes only $i=j$ (or $A=B$) at $n=0$. The three sums diverge
separately; their sum, written for all charges $q_a$ ($-1$ for electrons, $+1$ for
protons) at positions $\mathbf r_a$,
\begin{equation}
V=\frac12\sum_{n\in\mathbb Z}\;{\sum_{a,b}}'\,\frac{q_aq_b}{|\mathbf r_a-\mathbf r_b-n\Lc\hat x|},
\label{eq:vstd}
\end{equation}
is evaluated with the terms grouped cell by cell (the cell--cell interaction of neutral cells
decays as $|n|^{-3}$, so the sum converges absolutely). An electron thus interacts
with all images of all other charges and with its own images; the latter give
the configuration-independent constant $\sum_a q_a^2\sum_{n\ge1}(n\Lc)^{-1}$, which
cannot be omitted because it cancels the logarithmic divergence of the
other shells (each shell is neutral only with it), exactly as the Madelung
self term in Ewald summation. $V_{pp}$ is a constant for a fixed proton
geometry but is kept, since energies at different geometries are compared. There is no self-interaction of an electron with
its own charge distribution. We verified the implementation against
Eq.~(\ref{eq:vstd}) for point charges (narrow Gaussians) by direct cell-grouped
summation, to $10^{-12}$, and checked that the same classical periodic
configuration described in 2e and 4e cells gives the same energy per atom to
$2\times10^{-14}$ (SM, Sec.~S2): all differences between cells are many-body
finite-size effects of Eq.~(\ref{eq:vstd}). $H$ acts on wave functions that obey
the twisted boundary condition introduced below, with all integrals over one
cell, and we report the energy per atom, $E=\langle H\rangle/N_p$.

\subsection{Basis}
A primitive ECG for $N=N_e$ electrons is
\begin{equation}
\phi(\mathbf r)=\exp\!\big[-\tfrac12(\mathbf x-\mathbf q)^T G(\mathbf x-\mathbf q)
-\tfrac12\mathbf y^TG\mathbf y-\tfrac12\mathbf z^TG\mathbf z\big],
\end{equation}
where $\mathbf x,\mathbf y,\mathbf z\in\mathbb R^N$ collect the Cartesian
components of the electron coordinates, $G$ is an $N\times N$ positive
definite matrix and $\mathbf q$ contains the centres along the chain. The
Bloch function with twist $\kB$,
\begin{equation}
\Psi_\kB=\sum_{\mathbf m\in\mathbb Z^N}e^{i\kB\Lc\sum_a m_a}\,\phi(\mathbf r-\Lc\mathbf m\,\hat x),
\end{equation}
is quasi-periodic in each electron coordinate separately,
$\Psi(\dots,\mathbf r_a+\Lc\hat x,\dots)=e^{i\kB\Lc}\Psi$ for every $a$. This is the standard
twisted boundary condition of supercell many-body
calculations~\cite{Lin2001,Fraser1996}: the electrons of neighbouring cells are the
periodic images implied by this condition, and no further identification of
coordinates is made. Antisymmetry is
imposed with a spin function $\chi$ that is a product of singlet pairs,
$\mathcal A\Psi\chi$; matrix elements become
$\sum_P c_P\langle\phi_i|O|P\phi_j\rangle$ with $c_P=\mathrm{sgn}(P)\langle\chi|P_\sigma\chi\rangle$
(2, 24 and 720 permutations for $N=2$, 4, 6). Total spin is $S=0$.

\subsection{Matrix elements and the Coulomb lattice sum}
By the unfolding theorem~\cite{Varga_pergauss}, an element between Bloch sums is a lattice sum of
ordinary ECG integrals over the relative displacement $\mathbf n\in\mathbb Z^N$,
weighted by $e^{i\kB\Lc\sum n_a}$. With $C=G_i+G_j$, $K=G_iC^{-1}G_j$ and
$\bm\delta=\mathbf q_i-\mathbf q_j-\Lc\mathbf n$, the overlap and kinetic energy
of an image are
$S_\mathbf n=(2\pi)^{3N/2}(\det C)^{-3/2}e^{-\bm\delta^TK\bm\delta/2}$ and
$T_\mathbf n=S_\mathbf n(\tfrac32\mathrm{Tr}K-\tfrac12\bm\delta^TK^2\bm\delta)$.
Images are enumerated inside the ellipsoid
$\bm\delta^TK\bm\delta\le2\ln(1/\epsilon)$, $\epsilon=10^{-18}$.

The Coulomb energy (\ref{eq:vstd}) of an image is evaluated as follows. For an
image the electron coordinates are Gaussian distributed (means $\mathbf P$,
covariance $C^{-1}$), so each charge pair contributes a kernel
$F(\mu,\sigma)=\mathrm{erf}(|\mu|/\sigma)/|\mu|$ that depends only on the mean
separation $\mu$ and the width $\sigma$. We sum the images of each pair in
closed form,
\begin{multline}
\sum_{p\in\mathbb Z}F(\mu-p\Lc)\to F(\mu_r)+\frac{s(x_r)}{\Lc}\\
+\sum_{p\neq m}^{\rm unsat}\Big[F(\mu-p\Lc)-\frac1{|\mu-p\Lc|}\Big],
\label{eq:imgsum}
\end{multline}
with $m$ the nearest image, $\mu_r=\mu-m\Lc$, $x_r=\mu_r/\Lc$ and
$s(x)=-\psi(1-x)-\psi(1+x)=2\gamma_{\rm E}+2\sum_k\zeta(2k+1)x^{2k}$; the last sum
runs only over images for which the error function is not yet saturated
($|\mu-p\Lc|<6\sigma$). Together with a constant from the neutral background
this gives the exact neutral-cell energy without any cutoff (SM, Sec.~S2).
The formula agrees with brute-force summation to $10^{-14}$ relative.

\subsection{Twist averaging and observables}
The cell energy depends on $\kB$; twist averaging~\cite{Lin2001} over the
Brillouin zone of the cell reduces one-body finite-size effects. We use
$n_\kB$ Gauss--Legendre points in the zone ($E(-\kB)=E(\kB)$ halves the work),
9 or 17 during the optimization and 17 or 33 for final energies and spectra; the
convergence with $n_\kB$ is demonstrated in Sec.~\ref{sec:conv} (see also SM,
Sec.~S3).

For each $\kB$ we compute the density $n(x)$, the distribution of electron
separations along the chain,
\begin{equation}
g(u)=\frac{\Lc}{N(N-1)}\Big\langle\sum_{a\ne b}\delta(u-x_a+x_b)\Big\rangle,
\label{eq:g}
\end{equation}
normalized to one for uncorrelated electrons with uniform density, and Resta's
localization measure~\cite{Resta1998,Resta1999}
\begin{equation}
z=\big\langle e^{2\pi iX/\Lc}\big\rangle,\qquad X=\sum_ax_a,
\label{eq:z}
\end{equation}
whose modulus is 0 for a metal and approaches 1 for an insulator in the limit
of large cells; it defines a localization length
$\lambda^2=-(\Lc/2\pi)^2\ln|z|^2/N$. All are obtained from Fourier coefficients
evaluated analytically per image. The lowest few eigenvalues $E_s(\kB)$ of the
Hamiltonian at fixed twist define the many-body bands.

\section{Optimization}\label{sec:opt}
A four-electron function has 14 nonlinear parameters and a six-electron
function 27; the bases contain up to 2500 and 3000 functions, i.e.\ up to
$8\times10^4$ parameters that enter the energy through 24 or 720 permuted
lattice sums. We use three classes of tools and keep them distinct: the
stochastic variational method (SVM), deterministic gradient optimization,
and machine-learning (ML) elements. In all of them a function enters the
basis only after the exact energy of the enlarged basis has been computed and
found lower. The energy at each twist is therefore always a variational upper
bound for the finite-cell Hamiltonian: the ML components decide which candidates are tried and how quickly
they are assessed, never whether they are accepted.

\subsection{Stochastic variational method}
The basis is built one function at a time. With $N_b$ functions
$\phi_1,\dots,\phi_{N_b}$ in the basis, the Hamiltonian and overlap matrices $H$ and
$S$ at a given twist define the generalized eigenvalue problem $HC=SCE$; the
columns of $C$ are the eigenvectors, normalized as $C^\dagger SC=1$, and
$E={\rm diag}(E_1,\dots,E_{N_b})$ contains the eigenvalues. The lowest eigenvalue,
averaged over the twists, is the energy that is minimized.

In a \emph{growth step}, $n_{\rm trial}$ candidate functions are generated at random
(``trials''). For each candidate $\phi$ the overlap and Hamiltonian matrix
elements with the $N_b$ basis functions and with itself are computed, at all
twists in one pass over the lattice images. In the basis formed by the current
eigenvectors and the part of $\phi$ orthogonal to them, the Hamiltonian of the
enlarged problem is diagonal (the $E_r$) except for one bordering row and
column, the couplings $z_r$ of the new direction to the eigenvectors, and its
diagonal element $h$: an \emph{arrowhead} matrix. Its eigenvalues are the roots of
the secular equation
\begin{equation}
\varepsilon-h=\sum_r\frac{|z_r|^2}{\varepsilon-E_r},
\label{eq:secular}
\end{equation}
one below $E_1$ and one between each pair of consecutive
$E_r$~\cite{Golub1973,OLeary1990}, so the
new lowest eigenvalue follows from a one-dimensional root search after an
$O(N_b^2)$ transformation of the new row into the eigenbasis~\cite{varga95,suzuki98a}.
The candidate that gives the lowest twist-averaged energy is added. The cost
of a growth step is therefore proportional to $n_{\rm trial}N_b$ matrix elements, and
the number of trials per added function is the main control parameter of the
method. The basis is started either from scratch or from products of
optimized two-electron functions (one per H$_2$ unit), and the energy decreases
monotonically with $N_b$.

In the reference version of the method, used for comparison in
Table~\ref{tab:opt} and Fig.~\ref{fig:opt} and called \emph{uniform proposals},
candidates are drawn from fixed, physically motivated distributions: the
electrons are assigned to protons in Heitler--London pairs (with a small ionic
component) or, for 20\% of the candidates, at random; each electron is confined
near its proton with an exponent drawn log-uniformly between 0.1 and
40~bohr$^{-2}$ (widths 0.16--3.2~bohr), pair-correlation exponents of either sign
are drawn log-uniformly over 2.5 decades, and the centres lie within
$\pm0.25$~bohr of the proton (SM, Sec.~S4).
These distributions cover the relevant parameter range but are broad: most
candidates are poor, and the probability of drawing a good one decreases as the
basis grows, because the remaining improvements are small and specific.

Two refinements act on functions already chosen. In \emph{stochastic polishing}
the winning candidate of a growth step is perturbed randomly a few times with
decreasing amplitude, and each perturbation is kept if it lowers the energy. In
a \emph{refinement} or \emph{polish sweep} each function of the basis is in turn
removed and replaced by a better one, so that the basis size stays fixed while
the energy decreases; earlier functions, chosen when the basis was small, are
thereby adapted to the final basis. Removing $\phi_i$ is also a secular problem.
Writing the ground state of the reduced basis as $\Psi=\sum_ry_r\Phi_r$ in terms
of the current eigenvectors $\Phi_r=\sum_jC_{jr}\phi_j$, the coefficient of $\phi_i$ must
vanish, $\sum_rC_{ir}y_r=0$; minimizing $\sum_rE_r|y_r|^2$ under this constraint and
normalization gives $\sum_r|C_{ir}|^2/(E_r-\varepsilon)=0$, whose roots again interlace
the $E_r$. Both secular problems, including the update of the eigenvectors, are
solved in $O(N_b^2)$ operations with deflation and the Gu--Eisenstat construction
of numerically orthogonal eigenvectors~\cite{GuEisenstat1994} (SM,
Sec.~S5). This removes the $O(N_b^3)$ diagonalizations from growth and
polish steps (9-fold faster sweeps at $N_b=1150$, results identical to all printed
digits).

\subsection{Gradient optimization}
Derivatives of all matrix elements with respect to the parameters of a
function are computed with the elements at 1.8 times their cost (SM,
Sec.~S6). The Hellmann--Feynman gradient of the secular root then allows
optimization of each new function with the limited-memory
Broyden--Fletcher--Goldfarb--Shanno (L-BFGS) quasi-Newton
method~\cite{Nocedal1980,LiuNocedal1989}, which builds an approximate inverse
Hessian from the last few gradient differences (six to eight here), with a backtracking
line search. The same method is used in polish sweeps in which every
function is re-optimized against all others (log-Cholesky parametrization
$G=LL^T$ guarantees positivity). In the two-electron code all parameters of
all functions are in addition optimized jointly (whole-basis L-BFGS).

\subsection{Machine-learning elements}
The following elements are introduced in this work; they extend the stochastic
variational method by learning from the optimization itself.

\begin{figure*}[t]
\includegraphics[width=\textwidth]{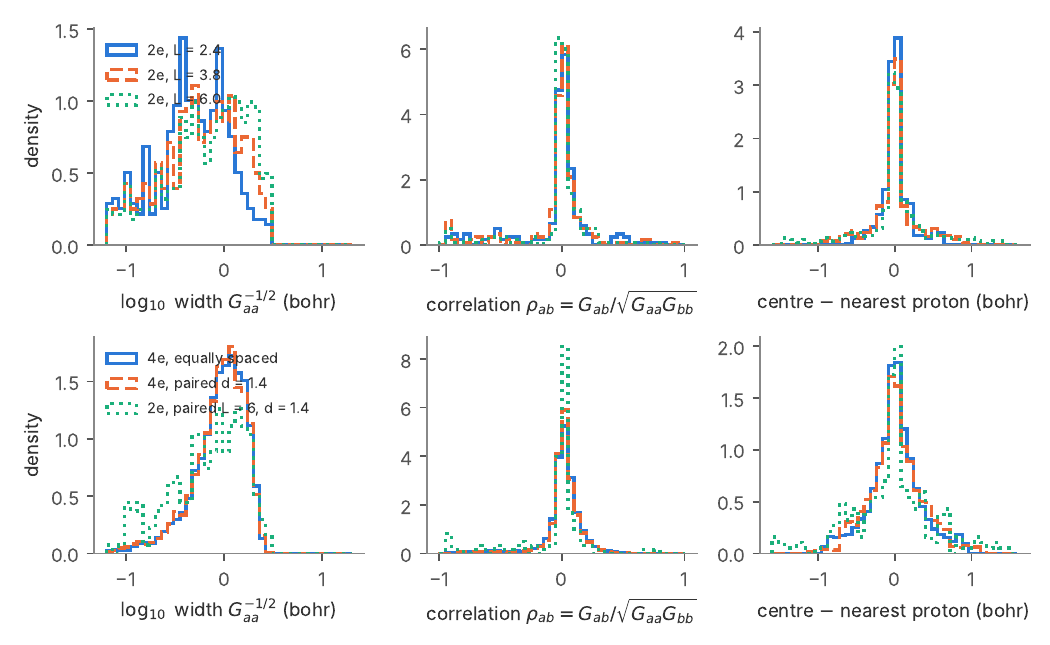}
\caption{Distributions of optimized nonlinear parameters. Left: single-electron
widths $G_{aa}^{-1/2}$; middle: correlation coefficients $\rho_{ab}$; right:
centres relative to the nearest proton. Top: 2e cells at three lattice
constants; bottom: 4e cells (equally spaced and paired, $L=3.7$) and a paired
2e basis at $L=6$. The narrow, structured shape of these distributions, compared with
the broad ranges sampled by the uniform proposals, motivates the learned proposals
of Sec.~\ref{sec:opt}C.}
\label{fig:params}
\end{figure*}

\emph{Learned proposal distributions.} Figure~\ref{fig:params} shows the
distributions of the parameters of optimized bases. They are far from the broad
distributions of the uniform proposals: single-electron widths cluster around
0.3--2~bohr, correlation coefficients $\rho_{ab}=G_{ab}/\sqrt{G_{aa}G_{bb}}$ lie near
zero with long tails, and most centres are within $\pm0.3$~bohr of a proton; the
distributions change only moderately with the lattice constant and between the
two- and four-electron cells, and the equally spaced and paired four-electron
chains give almost identical distributions. (Here $G_{ab}$ are the elements of the matrix $G$ of
Sec.~\ref{sec:method}B: $G_{aa}^{-1/2}$ is the width of the function in the
coordinate of electron $a$ when the other electrons are held fixed, and
$\rho_{ab}$, between $-1$ and 1, measures the explicit correlation between electrons
$a$ and $b$; $\rho_{ab}=0$ means no correlation factor.) Instead of sampling the broad
ranges, we
therefore learn the proposal distribution from the functions already selected,
an unsupervised generative model of good parameters. In the two-electron code
this is a kernel density estimate: half of the candidates are drawn from Gaussian
kernels (width 0.35 in the logarithms of the exponents and $0.05L$ in the centres)
placed on the parameters of the current basis, the other half from the uniform
proposals. In the four-electron code the learned proposals are evolutionary
mutations of a randomly chosen basis function. Its matrix is transformed as
$G\to M^TGM$, where $M$ is the unit matrix plus random entries of magnitude up to
0.08--0.3, which changes widths and correlations by up to a few tens of percent
while keeping $G$ positive definite, and its centres are shifted by up to
0.3~bohr. In one third of the mutations, in addition, the centre of one randomly
chosen electron is moved by one or more proton spacings, i.e.\ the electron is
reassigned from its proton to another one. This creates, from a good covalent
function, its ionic and charge-transfer variants and the resonance partners in
which an electron pair occupies the neighbouring bond, configurations that
small perturbations of the parameters cannot reach.

\emph{Transfer from smaller cells.} Optimized functions of a smaller cell are
reused as candidates in a larger one. Products of two-electron functions
start the four- and six-electron bases, and in the six-electron cell half of
the growth candidates are drawn from a pool of products of the optimized
four-electron functions (1500, from the converged four-electron basis at the
same lattice constant) and two-electron functions (12). The two-electron unit
can occupy any of the three two-proton segments of the six-electron cell, with
the four-electron function on the other two, so the pool contains
$1500\times12\times3=5.4\times10^4$ functions.

\emph{Adaptive stochastic-gradient optimizer.} In the two-electron code we
also tested the Adam optimizer~\cite{KingmaBa2015}, standard in neural-network
training, for polishing new functions, as an alternative to L-BFGS.

\emph{Multi-fidelity screening.} The cost of a matrix element is dominated by
the lattice sums, which are truncated where the image weight falls below a
tolerance (default $10^{-18}$). A low-fidelity energy with a loose tolerance
($10^{-8}$) is a cheap surrogate of the exact one: the candidates and the
gradient steps of a growth step are evaluated with it, and only the selected
function is re-evaluated with the exact tolerance and accepted on the exact
secular energy.

\subsection{Comparison}
Table~\ref{tab:opt} summarizes what each component buys (details in SM,
Sec.~S4). Each row compares two runs that differ only in the component named: the
\emph{reference} column is the run without it (uniform proposals or, for the
gradient rows, random trials only), the last column the run with it, both at
the same basis size and from the same starting basis; the wall times are for the
whole test on two cores (one core for the two-electron tests). The two-electron tests ($L=2.4$, one twist) grow 20
functions from scratch and are averages over three random seeds; the
four-electron tests are at $L=3.8$ with five twists; the six-electron tests at
$L=7.2$ with nine twists.

\begin{figure*}[t]
\includegraphics[width=\textwidth]{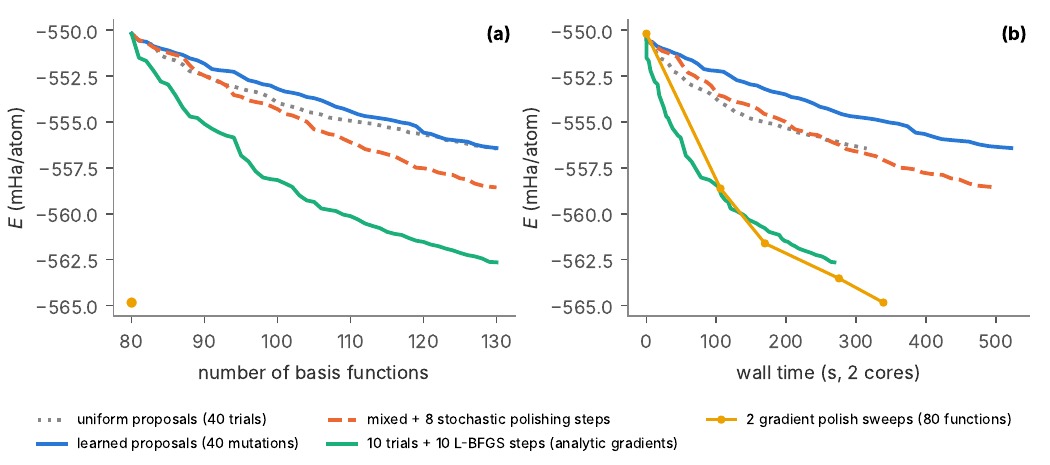}
\caption{Optimization strategies starting from the same 80-function
four-electron basis ($L=3.8$, five twists). (a) Energy versus basis size, (b) versus
wall time (two cores). Four strategies add 50 functions: uniform proposals (40 trials
per function), learned mutation proposals (40 trials), half mutations with eight stochastic
polishing steps per winner, and ten trials followed by ten L-BFGS steps with analytic
gradients. Two gradient polish sweeps instead re-optimize the 80 functions without adding any
(yellow point in (a)). Gradient-based strategies give the lowest energy both per function
and per unit time.}
\label{fig:opt}
\end{figure*}

Figure~\ref{fig:opt} compares complete strategies on one common starting point,
an 80-function four-electron basis at $L=3.8$ ($-0.550198$~Ha/atom). Four
strategies add 50 functions each: uniform proposals with 40 trials per function;
learned (mutation) proposals with 40 trials; half mutations plus eight
stochastic polishing steps of each winner; and ten trials followed by ten L-BFGS
steps with analytic gradients. A fifth strategy adds no functions and instead
applies two gradient polish sweeps to the 80 functions. Panel (a) compares the
strategies at equal basis size, i.e.\ the quality of the selected functions;
panel (b) at equal wall time, i.e.\ their efficiency.

The timings compare like with like. Within each test all runs used the same
machine and number of cores (two; one for the two-electron tests), the same code
build, twists, starting basis and acceptance criterion, and they differ only in
the component named, so the time ratios measure the cost of that component.
Three caveats apply. First, strategies that add the same number of functions
do not use the same computer time, and some (polish sweeps) add none; a fair
ranking therefore needs the comparison at equal wall time, Fig.~\ref{fig:opt}(b),
and the conclusions below are drawn from it rather than from panel (a). Second,
the four- and six-electron tests are single runs with one random seed (the
two-electron tests average three seeds): differences of a few hundredths of a
mHa/atom between stochastic runs, such as uniform versus mutation proposals at
130 functions, are not significant, whereas the differences on which the
conclusions rest are 10--100 times larger. Third, the timings were taken on one
or two cores. The matrix elements, which dominate the cost of all strategies,
parallelize almost perfectly, but on many cores the serial parts (secular
solves, line searches) gain weight (SM, Sec.~S7), so the ratios can shift by some tens of
percent; the ranking of the strategies is not affected. The multi-fidelity
comparison is fair in the strictest sense: with and without screening the runs
select the same functions (energies equal to $10^{-10}$~Ha/atom), so the time ratio
is the pure cost saving. The 4.1-fold speed-up quoted below compares the
original and the final code; the part due to screening alone is
1.4--1.5.

Three conclusions emerge. (i) Learned
proposals pay off where random sampling is inefficient: in the early growth
of a basis (two-electron code: the same energy with half the trials;
four-electron basis grown from scratch: $-0.55064$ versus $-0.54382$~Ha/atom)
and above all when the structure learned in a smaller cell is transferred to
a larger one (six-electron cell: a two to 2.6 times larger energy gain per
added function at $N_b=1500$). Once a basis is large, mutations of its own functions
no longer help (80$\to$130 functions: $-0.556426$ versus $-0.556450$ with uniform
sampling, at higher cost): the optimal parameters form a narrow, structured
distribution, and gradient steps move each candidate directly to it.
(ii) For the local optimization exact gradients with a quasi-Newton method
are decisively better than the ML optimizer: Adam polishing reaches
$-0.775759$~Ha/atom in 109~s, SVM growth followed by whole-basis L-BFGS
$-0.776370$ in 38~s. In the four-electron code ten trials plus ten L-BFGS
steps per function reach $-0.562648$~Ha/atom in 282~s, against $-0.556450$ in 326~s
for 40 random trials. (iii) Multi-fidelity screening is exact in its outcome
and cheap. In the six-electron cell a growth step at $N_b=150$ is 4.1 times
faster than with the original code; a factor 2.9 of this comes from a faster
inversion of the small Gaussian matrices and an exact tolerance of
$10^{-12}$, which leaves the energies unchanged to ten digits, and the screening
adds a factor 1.4. At $N_b=1500$ the screening alone gives a factor 1.5, with
energies identical to $10^{-10}$~Ha/atom. The saved time can buy more
candidates: with 30 instead of 10 trials the energy at $N_b=170$ is lower by
5.5~mHa/atom at 1.15 times the cost of the exact run with 10 trials
(0.4 of the cost with the original code), but at $N_b=1500$ the extra trials no
longer pay off, again because gradient steps dominate once the basis is large.
In short, the ML elements help most where they inject information that
random sampling lacks (the structure of a smaller cell, the distribution of
good parameters early in the growth) or where they reduce the cost of
evaluating candidates; the accuracy of the final basis is set by the exact
variational selection and by gradient optimization.

\begin{table*}[t]
\caption{Effect of the optimization components (energies in Ha/atom, wall times on
two cores, two-electron tests on one core; SM, Sec.~S4). SVM: stochastic variational method with uniform proposals;
ML: machine-learning element. $N_b$: number of basis functions; $N_b=80\to130$ means growth from 80 to
130 functions; time in parentheses.}
\label{tab:opt}
\begin{ruledtabular}
\begin{tabular}{llll}
component & test & reference & with component\\
\hline
\multicolumn{4}{l}{\emph{2e cell, $L=2.4$, $N_b=20$}}\\
ML: kernel-density proposals & 15 vs 30 trials & $-0.772760$ (12.7~s) & $-0.773787$ (7.7~s)\\
ML: Adam polish & vs SVM + L-BFGS & $-0.776370$ (38~s) & $-0.775759$ (109~s)\\
\multicolumn{4}{l}{\emph{4e cell, $L=3.8$}}\\
ML: mutation proposals & $N_b=80$ from scratch & $-0.543823$ & $-0.550638$\\
ML: mutation proposals & $N_b=80\to130$ & $-0.556450$ (326~s) & $-0.556426$ (536~s)\\
gradients (L-BFGS) & $N_b=80\to130$ & $-0.556450$ (326~s) & $-0.562648$ (282~s)\\
\multicolumn{4}{l}{\emph{6e cell, $L=7.2$}}\\
ML: transfer (4e$\times$2e pool) & $N_b=8\to20$ & $-0.44128$ & $-0.45424$\\
ML: transfer (4e$\times$2e pool) & gain per 100 added functions at $N_b=1500$ & 0.32~mHa & 0.65~mHa\\
ML: multi-fidelity screening & $N_b=1500\to1506$ & $-0.5123545$ (230~s) & $-0.5123545$ (156~s)\\
ML: screening, 30 trials & $N_b=150\to170$ & $-0.48856$ (68~s) & $-0.49404$ (78~s)\\
\end{tabular}
\end{ruledtabular}
\end{table*}

\section{Results}\label{sec:results}
The results are organized as follows. We first demonstrate the convergence of
the cell energies with respect to the two numerical parameters of a calculation,
the twist grid and the basis (Sec.~\ref{sec:conv}). Convergence with respect to the
cell size is a separate question and the main limitation; along the way we
identify and quantify an artefact of the smallest (two-electron) cell, which is
of general importance for periodic calculations and models: it is the extreme
form of the many-body finite-size error, it has a simple analytic form, and
removing it changes the equilibrium lattice constant (Secs.~\ref{sec:art}
and~\ref{sec:eos}). With converged four-electron cells we then turn to the physics
of the chain: the pairing (Peierls) instability and the role of quantum proton
motion (Sec.~\ref{sec:dimer}), the response to the boundary condition, which
distinguishes free-electron-like and insulating behaviour of small cells
(Sec.~\ref{sec:resp}), densities and correlation functions (Sec.~\ref{sec:dens}), the
many-body excitation spectrum (Sec.~\ref{sec:bands}), and the crossover to the
Mott--Heisenberg regime seen in the spin correlations and the momentum
distribution (Secs.~\ref{sec:mit} and~\ref{sec:mom}).

\subsection{Convergence with twists and basis}\label{sec:conv}
\begin{figure*}[t]
\includegraphics[width=\textwidth]{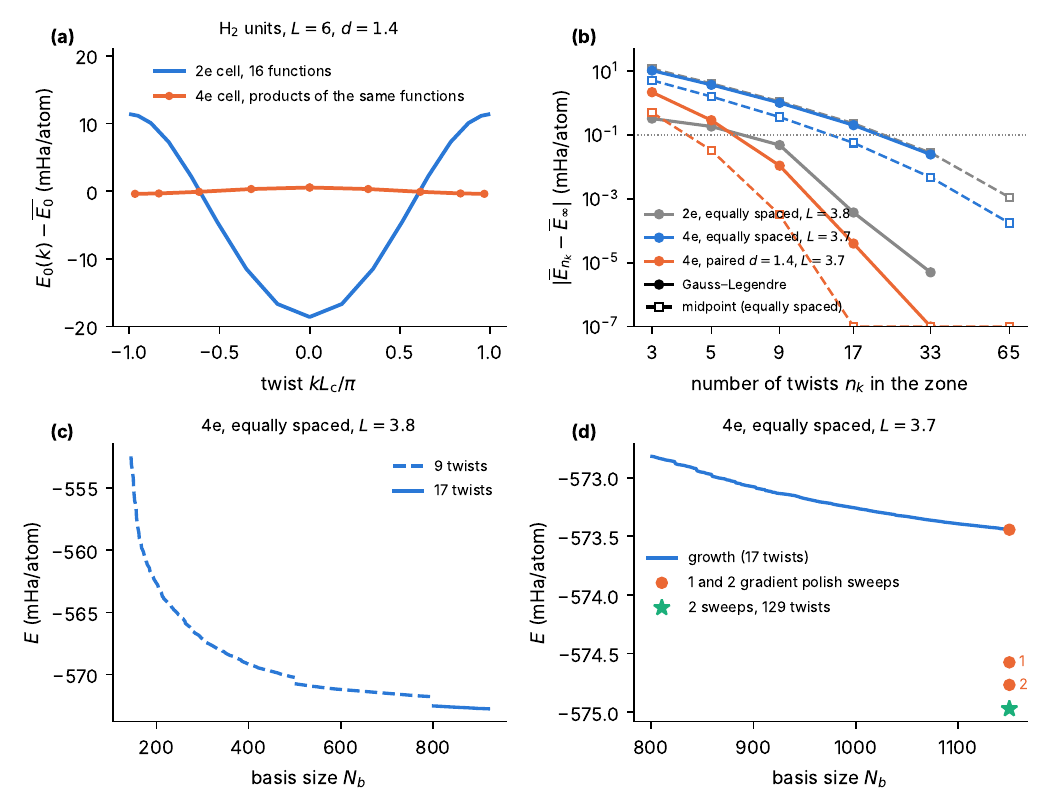}
\caption{Convergence with twists and basis. (a) Twist dependence of the ground-state energy for
separated H$_2$ units ($L=6$, $d=1.4$) relative to the twist average: 2e cell (16 functions,
33 twists) and 4e cell with the 256 products of the same functions; the twist is in units of
$\pi/\Lc$ of each cell. (b) Error of the twist average with $n_\kB$ Gauss--Legendre (solid) or
equally spaced midpoint (dashed) points, relative to the converged average (129 points), for the
2e cell ($L=3.8$, $N_b=240$) and the 4e cell ($L=3.7$; equally spaced $N_b=1150$ and paired $N_b=920$,
both after two polish sweeps); dotted line: 0.1~mHa/atom. (c) Energy versus basis size during the
growth of a 4e basis for the equally spaced chain at $L=3.8$, from 144 products of 2e functions;
9 twists (dashed) up to $N_b=800$, then 17. (d) Final stages at $L=3.7$: growth from $N_b=800$ to 1150
(17 twists), then one and two gradient polish sweeps at fixed $N_b$; star: the twice-polished basis
evaluated with 129 twists.}
\label{fig:conv}
\end{figure*}

Before turning to physics we demonstrate the convergence of the cell energy
with respect to the two numerical parameters of a calculation, the twist grid
and the basis (Fig.~\ref{fig:conv}).

\emph{Twist dependence.} The energy of a cell depends strongly on the twist $\kB$,
and the twist average is an integral over the zone that must be converged in its
own right. Figure~\ref{fig:conv}(a) shows an example, separated H$_2$ units at
$L=6$, $d=1.4$: in the 2e cell the ground-state energy varies by 30~mHa/atom (60~mHa
per cell) across the zone, whereas the same functions in the 4e cell vary by only
0.9~mHa/atom, as expected for nearly isolated molecules. (The large variation in
the 2e cell is part of the artefact discussed in Sec.~\ref{sec:art}.) For the equally
spaced chain the variation in the 4e cell is 85~mHa/atom at $L=3.7$
(Sec.~\ref{sec:resp}).

\emph{Twist quadrature.} To measure the quadrature error we evaluated $E_0(\kB)$ at
129 Gauss--Legendre points with fixed converged bases, represented it by its
Legendre expansion, and computed the twist average for smaller grids
[Fig.~\ref{fig:conv}(b)]. Two kinds of behaviour occur. In the 2e cell $E_0(\kB)$
has a cusp at the zone boundary, where the even and odd states cross; there
Gauss--Legendre points converge rapidly (0.05, $4\times10^{-4}$ and
$5\times10^{-6}$~mHa/atom with 9, 17 and 33 points at $L=3.8$), whereas equally spaced
(midpoint) points, which treat $E_0(\kB)$ as a smooth periodic function, converge
only algebraically (0.23~mHa/atom with 17 points). In the 4e cell $E_0(\kB)$ is smooth
and periodic, and the convergence is set by its rapid variation near $\kB=0$,
where the two configurations of the half-filled shell are nearly degenerate. For
the paired chain, whose spectrum is gapped, 17 Gauss--Legendre points are
converged to $4\times10^{-5}$~mHa/atom. The equally spaced chain is the most demanding
case: at $L=3.7$ the Gauss--Legendre averages are too high by 1.0, 0.20 and
0.025~mHa/atom with 9, 17 and 33 points (equally spaced points do somewhat better
here, 0.06~mHa/atom with 17 points). Comparing 17- and 33-point averages for the
bases of Sec.~\ref{sec:mit} gives the same picture across the chain: the 17-point
error of the equally spaced chain is 0.5~mHa/atom at $L=2.8$, 0.2~mHa/atom near
equilibrium, 0.1~mHa/atom at $L=4.0$ and negligible for $L\ge5.6$. The 4e energies of
the equally spaced chain quoted below, which use 17 points unless stated
otherwise, are therefore too high by this amount; it changes the equilibrium
lattice constant by less than 0.01~bohr, but it reduces the pairing energies of
the compressed chain (Sec.~\ref{sec:dimer}). Excitation energies and spectra use 33
points.

\emph{Basis convergence.} Figure~\ref{fig:conv}(c) shows the growth of a 4e basis for
the equally spaced chain at $L=3.8$, starting from 144 products of 2e functions
($-552.2$~mHa/atom): the energy falls by 18~mHa/atom over the first 350 added
functions and by 0.19~mHa/atom over the last 100 ($N_b=820\to920$). (The step at
$N_b=800$ is the change from 9 to 17 twist points, 0.73~mHa/atom, the quadrature error
discussed above.) Panel (d) shows the final stages at $L=3.7$: growth from
$N_b=920$ to 1150 lowers the energy by 0.32~mHa/atom (0.11 over the last 100
functions), the first gradient polish sweep, which re-optimizes every function,
by a further 1.13~mHa/atom and the second by 0.19~mHa/atom. Each step lowers the
energies at $L=3.5$, 3.7 and 4.0 by nearly the same amount (spread
$\le0.07$~mHa/atom; SM, Table~S1), so energy differences along the
equation of state converge much faster than absolute energies. The two errors are
of different kinds: the twist-quadrature error is measured directly (above),
whereas the remaining basis error can only be estimated from the convergence
trend; we estimate it as 0.1--0.2~mHa/atom for absolute energies of the polished
bases and below 0.1~mHa/atom for energy differences. The paired chain converges faster:
the two sweeps lower it by 0.9~mHa/atom against 1.6~mHa/atom for the equally
spaced chain at $L=3.7$. With 129 twist points the polished $L=3.7$ energy is
$-0.574972$~Ha/atom [star in Fig.~\ref{fig:conv}(d)], 0.20~mHa/atom below its
17-point value.

\subsection{The two-electron cell and its artefact}\label{sec:art}
\begin{figure*}[t]
\includegraphics[width=\textwidth]{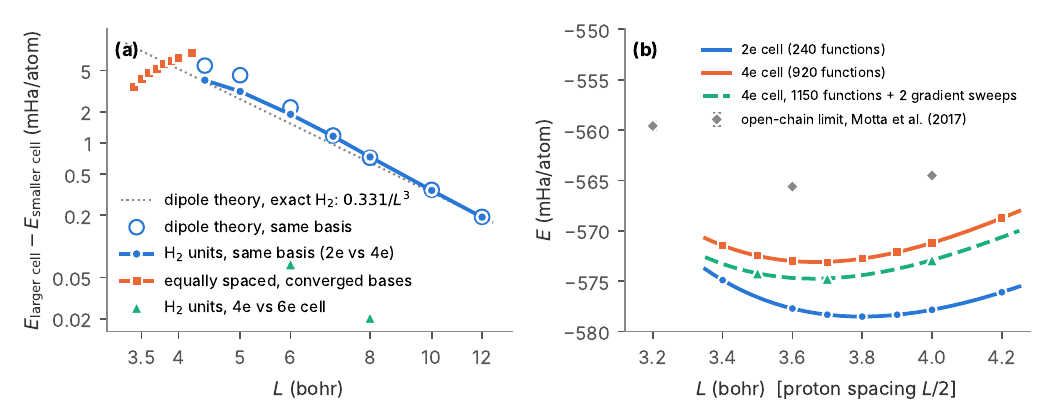}
\caption{(a) Cell-size error per atom. Blue: H$_2$ units ($d=1.4$), the same basis
functions in the 2e and 4e cells; dotted line: dipole-fluctuation prediction
$\frac7{16}\zeta(3)|K|/L^3=0.331/L^3$ for the exact H$_2$ wavefunction, open circles: the same
prediction evaluated with the basis functions of each $L$ [Eq.~(\ref{eq:K})]; green triangles: 4e
versus 6e cells (same functions); orange: equally spaced chain, independent
converged bases in the 2e and 4e cells. (b) Equation of state of the equally
spaced chain: 2e cell ($N_b=240$), 4e cell ($N_b=920$ per point) and 4e
cell after extension to $N_b=1150$ and two gradient polish sweeps (three
points, shift interpolated). Grey diamonds: thermodynamic limit from open chains,
complete basis set (AFQMC with DMRG correction, Table VI of Ref.~\cite{PhysRevX.7.031059}). Twist averages with 33 (2e) and 17 (4e)
Gauss--Legendre points.}
\label{fig:artefact}
\end{figure*}

In the 2e cell the equally spaced chain binds at $L_{\rm eq}=3.798$~bohr with
$E=-0.578524$~Ha/atom ($N_b=240$, converged to $\sim3\times10^{-6}$~Ha/atom; equation of state in
Fig.~\ref{fig:artefact}(b), energies in SM, Table~S2). Its
pairing curves, however, level off at $-0.5892$~Ha/atom for $L\ge5$~bohr,
1.9~mHa \emph{below} the isolated H$_2$ molecule ($-0.587237$~Ha/atom~\cite{Kolos1986}),
although H$_2$ molecules 4.6~bohr apart interact by only $\sim0.1$~mHa. The
twist dependence is equally telling [Fig.~\ref{fig:conv}(a)]: at $L=6$, $d=1.4$ the
energy of the 2e cell varies by 30~mHa/atom across the zone, the same functions in
the 4e cell by 0.9~mHa/atom.

To isolate the cause we evaluate the \emph{same} functions in larger cells:
a two-electron basis $\{\phi_i\}$ optimized for the 2e cell is used as
products $\phi_i(1,2)\phi_j(3,4)$ in the 4e cell (and as triple products in the
6e cell). For separated H$_2$ units ($d=1.4$) the product space is equivalent
to the 2e space, so energy differences measure the cell-size error alone
(for widely separated units the 2e and 4e energies of the same functions
agree to $2\times10^{-7}$~Ha, which verifies the equivalence). The 2e cell is always lower; the difference
scales as $L^{-3}$ [Fig.~\ref{fig:artefact}(a); SM, Table~S3],
and the 4e--6e difference confirms the exponent: fitting
$E_\infty-C/\Lc^\alpha$ to 2e, 4e and 6e cells gives $\alpha=2.9$ ($L=6$) and 3.1
($L=8$) (SM, Table~S4).

The coefficient follows from the multipole expansion. In a cell of length $\Lc$
holding one molecule, the molecule in cell $n$ is a rigid copy of the central
one: all its coordinates are those of the central molecule shifted by $n\Lc$.
Expanding $\sum_{a,b}q_aq_b/|n\Lc\hat x+\mathbf r_a-\mathbf r_b|$ over all charges of the
molecule and its copy, the terms $a=b$ (a charge and its own image) are the
constant $q_a^2/(n\Lc)$ and contribute nothing beyond it; with neutrality the
remaining terms give, at order $\Lc^{-3}$, the interaction of the instantaneous
dipole $\mathbf D=\sum_aq_a\mathbf r_a=-(\mathbf r_1+\mathbf r_2)$ with an identical dipole,
$(D_y^2+D_z^2-2D_x^2)/(n\Lc)^3$. For independent molecules (a real crystal, or the
other molecule of a larger cell) the corresponding term vanishes because
$\langle\mathbf D\rangle=0$. Summing over $n$, the energy per molecule exceeds that of
independent molecules by $\zeta(3)K/\Lc^3$ with
\begin{equation}
K=\langle D_y^2+D_z^2-2D_x^2\rangle
=4\big[\langle y_1^2\rangle-\langle x_1^2\rangle+C_{12}^{y}-C_{12}^{x}\big],
\label{eq:K}
\end{equation}
evaluated with the isolated-molecule wavefunction (bond along $x$, $\langle\mathbf r_a\rangle=0$),
where $C_{12}^{x}=\langle\delta x_1\delta x_2\rangle$ and $C_{12}^{y}=\langle\delta y_1\delta y_2\rangle$ are the
intramolecular dipole covariances.
A 2e cell has copies at all $n$, a 4e cell only at even $n$ (its two molecules are
independent), so
$E_{2e}-E_{4e}=\frac7{16}\zeta(3)K/L^3$ and $E_{4e}-E_{6e}=\frac12\zeta(3)K(\frac18-\frac1{27})/L^3$ per
atom. The $x^2$ terms arise from the interaction of each electron's image with the
protons and the other electron of the central molecule, which in a real
crystal would belong to an independent molecule; $C_{12}$ arises from the
electron's interaction with the image of its partner.

For the converged isolated H$_2$ wavefunction ($N_b=400$, $E=-1.1744648$~Ha) we find
$\langle x_1^2\rangle=1.0235$, $\langle y_1^2\rangle=0.7617$, $C_{12}^x=-0.1596$ and $C_{12}^y=-0.0551$~bohr$^2$,
so $K=-0.629$ and $E_{4e}-E_{2e}=0.331/L^3$~Ha per atom. Electron correlation reduces
the artefact by 40\%: with $C_{12}=0$ the coefficient would be 0.551. Because the
numerical comparison uses the 16-function bases of each $L$, we also evaluate
Eq.~(\ref{eq:K}) with exactly those functions [open circles in
Fig.~\ref{fig:artefact}(a)]: the predicted coefficients 0.405, 0.368, 0.353 and 0.334 at
$L=7$, 8, 10 and 12 agree with the computed 2e--4e differences (0.398, 0.375, 0.348
and 0.332) to 0.6--2\%; for $L\le6$, where the molecules are only 3--4.6~bohr apart,
higher multipoles and the response of the wavefunction to its images reduce the
ratio to 0.70--0.86. For the six-function bases of the 6e sequence the prediction
for the 4e--6e difference is 0.0134 and 0.0106 at $L=6$ and 8 against 0.0146 and
0.0105 computed (SM, Table~S5). The artefact is therefore quantitatively a
first-order dipole-fluctuation effect of the rigidly copied molecule. It is the
one-dimensional, single-molecule limit of the many-body finite-size error
discussed for three-dimensional periodic
simulations in Refs.~\cite{Fraser1996,Williamson1997,Kent1999,Drummond2008}. Adding the
correction to the large-basis 2e energy at $L=6$, $d=1.4$ gives
$-0.589108+0.001888=-0.587220$~Ha/atom, within 0.02~mHa of H$_2$.

The established finite-size corrections for periodic simulations address
exactly this term: the leading $\zeta(3)K/\Lc^3$ error of the potential energy,
Eq.~(\ref{eq:K}), which arises because the instantaneous dipole $\mathbf D$ of
the molecule in the cell interacts with identical, rigidly copied dipoles in all
its periodic images instead of with independently fluctuating ones. In the model
periodic Coulomb (MPC) interaction~\cite{Fraser1996,Williamson1997,Kent1999} the
electron--electron interaction is the bare $1/r$ within the cell (minimum image),
and the interaction of an electron with the periodic images is taken through the
mean charge density (a Hartree term) rather than through the instantaneous
positions of the image electrons; the electron--proton interaction remains the
full periodic one. For the rigidly copied molecule this replaces
$\langle D_y^2+D_z^2-2D_x^2\rangle$ by $\langle\mathbf D\rangle^2=0$, so MPC removes the leading
$L^{-3}$ error of the potential energy at first order, including both the
self-image contribution (the $x^2$ terms) and the partner-correlation contribution
($C_{12}$). It does not remove the effect of the image correlation on the
wavefunction itself, which enters at higher order ($\propto L^{-6}$ for separated
molecules), nor one-body (kinetic) finite-size effects, which twist averaging
addresses. Structure-factor corrections~\cite{Chiesa2006,Drummond2008} address the same
term through the small-$k$ behaviour of $S(k)$, which for a molecular crystal is
set by the same dipole fluctuations. For the equally spaced chain the
exchange--correlation hole is not compact on the scale of the cell, and the
large discrepancy near equilibrium found below (Sec.~\ref{sec:eos}) indicates
that the error there goes beyond this leading multipole. The dipolar formula is
the first-order term of an expansion in $1/L$ that is controlled only when the
molecules are well separated compared with their size; it describes the
asymptotic cell-size error of separated units, not the full finite-size error of
the equally spaced chain near equilibrium, where the electrons are delocalized
over neighbouring atoms and no such expansion applies.

\subsection{Equation of state of the equally spaced chain}\label{sec:eos}
For the equally spaced chain the product space is not adequate (it cannot
delocalize an electron from one H$_2$ unit to the next), and we optimize
four-electron bases directly: $N_b=800$ at $L=3.8$, extended to $N_b=920$ at each
$L$ with identical protocol, and at three points to $N_b=1150$ followed by two
gradient polish sweeps. The 2e--4e difference is 3.4--7.4~mHa/atom and \emph{grows} with $L$
(Fig.~\ref{fig:artefact}a), opposite to the separated-molecule law: the
stretched chain is more strongly correlated, and the 2e cell overbinds it most.
Consequently the equilibrium moves inward (Fig.~\ref{fig:artefact}b):
$L_{\rm eq}=3.66$~bohr (proton spacing 1.83~bohr) with $E=-0.57477$~Ha/atom in the
4e cell, compared with $3.80$~bohr and $-0.57852$ in the 2e cell (with the accuracy
established in Sec.~\ref{sec:conv}).

Two kinds of convergence must be distinguished. Within the periodic model
defined by the 4e cell, the energies are variational and converged to
0.1--0.2~mHa/atom with respect to the basis (SM, Sec.~S3). Convergence of this
model towards the infinite chain is a separate question, which we cannot settle
by computing larger cells: a converged 6e basis for the equally spaced chain
would cost weeks (an element is 30--100 times more expensive than in the 4e
cell). We therefore assess the cell-size error by direct comparison with an
independent thermodynamic-limit benchmark.

The benchmark study of Ref.~\cite{PhysRevX.7.031059} obtained the thermodynamic limit
in a different way: most of its methods treat finite chains with open
boundaries ($N$ up to 102 atoms) and extrapolate in $1/N$, and periodic
supercells or rings serve as cross-checks; its complete-basis-set equation of
state (AFQMC with a DMRG correction) has its minimum at a proton spacing of
1.859(3)~bohr with $E_0=-0.5659(3)$~Ha/atom. Our equilibrium spacing in the 4e
cell, 1.83~bohr, agrees with this to 0.03~bohr. The energy does not agree
[Fig.~\ref{fig:artefact}(b)]: at the three lattice constants where both are
available ($L=3.2$, 3.6 and 4.0 in our notation) the 4e cell lies 7--9~mHa/atom
\emph{below} the reference values, far more than the basis error. Since our
energies are variational for each cell, the difference is a cell-size error of
the periodic cell, unless the reference itself is in error. Could the open ends
of the reference chains be responsible? An end atom lacks one neighbour, so an
open chain is less bound per atom than the infinite chain, by an end energy
$2\epsilon_{\rm end}/N$ for a chain of $N$ atoms. If each end costs about half of
the binding energy per atom relative to free atoms, $\epsilon_{\rm end}\approx40$~mHa,
this is 8~mHa/atom at $N=10$ and 0.8~mHa/atom at $N=100$. Because it varies as
$1/N$, the extrapolation over chains with $N$ up to 102 removes it, and the
residual, of order $N^{-2}$, is far below 1~mHa/atom. The reference also
cross-checked the open-chain limit against periodic calculations, and its quoted
uncertainty is 0.3~mHa/atom. An open-end error of the reference therefore cannot
account for 7--9~mHa/atom, and the six-electron cells below confirm that the
difference decreases as our cell grows.
Using the reference as $E_\infty$, the 2e and 4e cells give
$(E_{2e}-E_\infty)/(E_{4e}-E_\infty)=1.6$--2.0, which would suggest a slow decay
$\Lc^{-\alpha}$ with $\alpha\approx0.7$--1. The 2e cell, however, carries the additional
image artefact of Sec.~\ref{sec:art} and is not on the asymptotic curve, and
six-electron cells, available for the stretched chain (below), show a much faster
decay. An extrapolation from the 2e and 4e cells, which must assume an exponent,
is therefore not reliable, and we do not use one. The four-atom cell retains a
large interaction of the electrons with their own periodic images; the
equilibrium spacing is much less affected because this error depends only
weakly on $L$. Open-chain extrapolation and periodic small cells approach the
limit from opposite sides; larger periodic cells, or a correction for the image
interaction, are needed to close the gap. Such corrections have been developed
for three-dimensional periodic simulations: a model periodic Coulomb
interaction that removes the spurious interaction of the exchange--correlation
hole with its images~\cite{Fraser1996,Williamson1997,Kent1999}, corrections based on
the static structure factor~\cite{Chiesa2006,Drummond2008}, and finite-size
density functionals~\cite{Kwee2008}.

As a consistency check, not as a correction scheme, we estimated the leading
structure-factor correction for the chain. For
electrons confined transversely to a Gaussian profile of variance $b^2$ per
direction, the interaction along the chain is $v(k)=e^{k^2b^2}E_1(k^2b^2)$, logarithmic
at small $k$, and the potential energy omitted by the discrete sum over the
wave vectors of the cell is, per electron,
$\Delta V\approx(2\pi)^{-1}\int_0^{\pi/\Lc}v(k)S(k)\,dk$~\cite{Chiesa2006,Drummond2008}. The cell
provides $S(k)$ only at $k=2\pi m/\Lc$; at the smallest of these $S=0.39$--0.43 for
$L\le4$ and 0.23 at $L=7.2$. Interpolating linearly between $S(0)=0$ and this value
(as for a metal) with $b^2=0.75$~bohr$^2$ gives $\Delta V=21$, 18, 17 and 7.8~mHa/atom at
$L=2.8$, 3.6, 4.0 and 7.2 (15--24~mHa/atom at $L\le4$ for $b^2=0.5$--1); a quadratic
interpolation (as for an insulator) gives 6.1, 5.3, 5.0 and 2.4~mHa/atom (SM,
Table~S6). The discrepancy with the benchmark, 10.1, 9.1, 8.4 and
2.9~mHa/atom, lies between the two estimates, follows the same trend with $L$ and
is close to half of the linear estimate for $L\le5$. The correction therefore has
the right sign, magnitude and $L$ dependence, but it brackets rather than
removes the discrepancy: $S(k)$ below the smallest wave vector of a four-atom cell
is not determined by a single cell size, the two interpolations differ by a factor
of three, and the accompanying kinetic-energy correction is not included. The
estimate is therefore a check of sign and magnitude, not a quantitative
correction for the hydrogen chain.

A third cell size gives direct evidence for the stretched chain. Six-electron
cells at $L=6.4$ and 7.2, grown to $N_b=3000$ with the transfer pool of
Sec.~\ref{sec:opt}, give $-0.52619$ and $-0.51576$~Ha/atom. The energy still
decreases, by 0.08 and 0.07~mHa/atom per 100 functions, and extrapolating the
decreasing rate gives estimates of $-0.5269$ to $-0.5275$ and $-0.5164$ to
$-0.5168$~Ha/atom for the complete basis (SM, Table~S7). These are
not converged values: the range reflects the model assumed for the remaining
basis gain, and the six-electron energies serve as evidence for the finite-size
trend rather than as benchmarks. The four-electron cells, grown to $N_b=2500$, are
converged to 0.01~mHa/atom. Going from four to six atoms per cell raises the
energy by 2.7--3.3 ($L=6.4$) and 2.2--2.6~mHa/atom ($L=7.2$) and removes 57--70\% and
71--86\% of the discrepancy with the benchmark; the six-electron cell lies 1.4--2.0
and 0.4--0.9~mHa/atom below it. With the benchmark as $E_\infty$ this corresponds to
an effective exponent $\alpha\approx2$--3 ($L=6.4$) and 3--5 ($L=7.2$) for a decay
$\Lc^{-\alpha}$. Because it rests on two cell sizes, on the estimated basis limit of
the six-electron cell and on the external benchmark, this is an effective exponent,
not a determination of the asymptotic law; it is consistent with the $\Lc^{-3}$
expected for an insulator, for which $S(k)\propto k^2$ at small $k$.
Consistently, the quadratic (insulating) structure-factor estimate at $L=7.2$,
2.4~mHa/atom, is close to both the discrepancy of the four-electron cell
(2.9~mHa/atom) and the four-to-six change. The observed trends are thus consistent
with a relatively rapid convergence with cell size in the stretched regime. Whether the decay
is equally fast near equilibrium, where the correlation length is longer and the
discrepancy of the four-electron cell is three times larger, cannot be decided
from the present cells; six-electron cells at $L\le4$ are much more expensive
because the functions are diffuse.

\subsection{Dimerization}\label{sec:dimer}
\begin{figure}[t]
\includegraphics[width=\columnwidth]{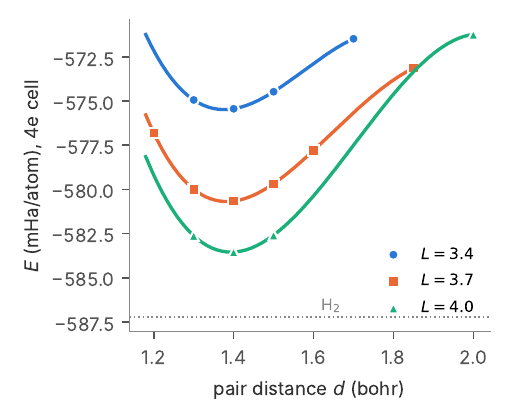}
\caption{Pairing in the 4e cell: energy per atom versus intra-pair distance $d$
at three lattice constants; the right-most point of each curve is the
equally spaced chain ($d=L/2$). $N_b=920$ per point, 17 twists. Dotted:
isolated H$_2$.}
\label{fig:dimer}
\end{figure}

Figure~\ref{fig:dimer} shows the energy of the paired chain in the 4e cell
($N_b=920$ per point; SM, Table~S8). At every lattice constant the
equally spaced chain is a maximum, and the optimal pair distance is
1.38--1.40~bohr, close to the H$_2$ bond length (the 2e cell gives 1.43--1.44; SM,
Table~S9). The pairing energy, the energy of the equally spaced chain
relative to the paired minimum, is a difference of two energies that converge at
different rates: the equally spaced chain is more strongly correlated, and
extending its basis from $N_b=920$ to the converged level lowers it by 1.6~mHa/atom
at $L=3.7$, against 0.9~mHa/atom for the paired chain (SM, Table~S1).
The $N_b=920$ curves of Fig.~\ref{fig:dimer} (pairing energies 4.0, 7.5 and
12.3~mHa/atom at $L=3.4$, 3.7 and 4.0) therefore overestimate the pairing energy
by about 0.7~mHa/atom. With converged bases (below and SM, Table~S10) the
pairing energy is 3.4~mHa/atom at $L=3.4$ and 6.8~mHa/atom at $L=3.7$ with 17 twist
points, and 3.1 and 6.7~mHa/atom with 33 points, which remove the twist-quadrature
error of the equally spaced chain (Sec.~\ref{sec:conv}). The remaining quadrature error
of the 33-point values is measured to be below 0.03~mHa/atom; the remaining basis
error, estimated from the convergence trend, is about 0.2~mHa/atom. The energy of the paired chain decreases monotonically towards
that of separated molecules as $L$ grows ($-0.5755$, $-0.5807$, $-0.5835$~Ha/atom):
without external pressure the chain falls apart into H$_2$ molecules, and the
minimum of the equally spaced chain is stationary only under the
constraint of equal spacing.

The curvature of $E(d)$ at the minimum gives the force constant of the
intra-pair stretching mode, 0.29, 0.33 and 0.38~Ha/bohr$^2$ per pair at $L=3.4$,
3.7 and 4.0, i.e.\ harmonic frequencies of 3920, 4140 and 4450~cm$^{-1}$
(reduced mass $m_p/2$; free H$_2$: 4401~cm$^{-1}$); the bond softens under compression.
The zero-point energy of this mode, 9--10~mHa per pair, is comparable to the
energy gained by pairing in the compressed chain. Like all previous calculations
of the chain~\cite{PhysRevX.7.031059,Motta2020}, our electronic-structure
calculations treat the protons as classical point charges; this comparison
shows that, for the compressed chain, this is an approximation whose
consequences must be examined. We do so below in a simple model; a treatment
of electrons and protons on the same footing with ECGs, which is possible in the
same framework, is left for future work.

\begin{figure*}[t]
\includegraphics[width=\textwidth]{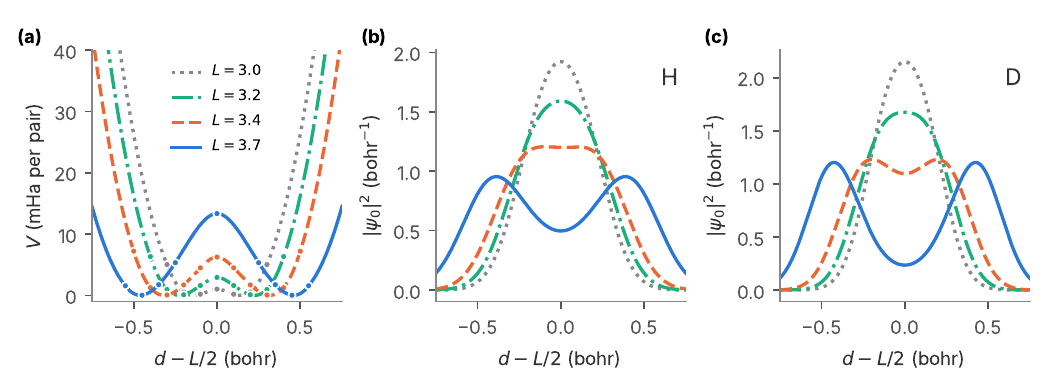}
\caption{(a) Energy per pair versus the dimerization coordinate $x=d-L/2$ (symmetric
by construction; points: computed, $N_b=920$, converged twist averages (33 twists, 65 for the equally spaced points at $L=3.0$ and 3.2); lines: spline),
relative to the minimum. (b), (c) Ground-state probability distribution of $x$ for
hydrogen and deuterium (reduced mass $m/2$ per pair).}
\label{fig:dwell}
\end{figure*}

To quantify this we computed $E(d)$ from $d=1.2$~bohr to equal spacing at
$L=3.0$, 3.2, 3.4 and 3.7 with one converged protocol (gradient growth to $N_b=920$
and one gradient polish sweep, that of Sec.~\ref{sec:mit}; SM, Table~S10).
All energies used below are converged in the twist average: 33 twist points,
and 65 for the equally spaced points at $L=3.0$ and 3.2, where the quadrature
error is largest (Sec.~\ref{sec:conv}). The pairing energy, the barrier between the two
dimerization patterns, is 0.51, 1.46, 3.12 and 6.68~mHa/atom at $L=3.0$, 3.2, 3.4
and 3.7; with 17 twist points it would be 0.97, 1.84, 3.38 and 6.86~mHa/atom, too
large because the equally spaced chain is the slowest to converge with the
twist grid. The pairing energy does not vanish down to $L=3.0$: in the
Born--Oppenheimer picture the chain stays dimerized. Because the two patterns
$d$ and $L-d$ are equivalent, the energy per pair as a function of $x=d-L/2$ is a
symmetric double well [Fig.~\ref{fig:dwell}(a)]. Solving the Schr\"odinger
equation for $x$ with the reduced mass $m/2$ of the pair (each pair moving
independently in this potential, with the electronic energy of the 4e cell)
gives the proton distributions of Fig.~\ref{fig:dwell}(b,c) (SM, Table~S11). For
hydrogen the zero-point energy in the well, 5.2--7.1~mHa per pair, exceeds the
barrier (1.0 and 2.9~mHa per pair) at $L=3.0$ and 3.2 and is close to it at $L=3.4$
(5.6 versus 6.3~mHa), where the tunnelling splitting (6.9~mHa) is as large as the
barrier. For $L\le3.4$ the distribution of $d$ is therefore peaked at equal
spacing ($|\psi_0(0)|^2/\max|\psi_0|^2=0.99$--1.00): within the independent-pair
approximation, proton zero-point motion produces a probability distribution
peaked near equal spacing. At $L=3.7$ the distribution is bimodal but
strongly delocalized ($|\psi_0(0)|^2/\max=0.52$; tunnelling splitting 2.4~mHa).
Deuterium is more classical: its distribution is bimodal already at $L=3.4$ (0.89)
and at $L=3.7$ the weight at equal spacing drops to 0.20. A Morse fit instead of
the spline gives the same picture (zero-point energies within 10\%; at $L=3.7$,
0.67 and 0.29 instead of 0.52 and 0.20). With 17-point twist averages, which
overestimate the barriers, the probabilities are almost the same (0.51 and 0.19
at $L=3.7$), so the conclusion does not depend on the twist error. In this model the
change from a bimodal to a single-peaked distribution occurs near
$L\approx3.5$ for H and at shorter $L$ for D, a sizeable isotope effect.
The model neglects the collective dimerization modes and the correlations
between the motions of neighbouring pairs, and it uses 4e-cell energies, which
overestimate the pairing energy slightly (Sec.~\ref{sec:art}). A locally
symmetric distribution of a single pair coordinate does not establish the
absence of long-range dimerization in the infinite chain, which is a question
about the collective proton state; the result indicates that quantum proton
motion is quantitatively important for the compressed chain, not where (or
whether) long-range dimerization disappears. Neither the present
electronic-structure calculations nor those of Refs.~\cite{PhysRevX.7.031059,Motta2020}
include this effect, and models of the compressed chain that treat the protons
classically should be regarded with corresponding caution.

\subsection{Free-electron-like versus insulating response}\label{sec:resp}
In a finite cell the twist dependence of the ground-state energy measures
the sensitivity of the system to the boundary condition, which is Kohn's
criterion for metallic behaviour~\cite{Kohn1964}: for an insulator it decays
exponentially with the cell size, for a metal algebraically. For free
fermions in one dimension the total energy varies by $\sim v_F/\Lc$ with the
twist, so the dispersion per atom, $W=\max_\kB E_0-\min_\kB E_0$, scales as
$N^{-2}$ with the number of atoms per cell.

\begin{figure*}[t]
\includegraphics[width=\textwidth]{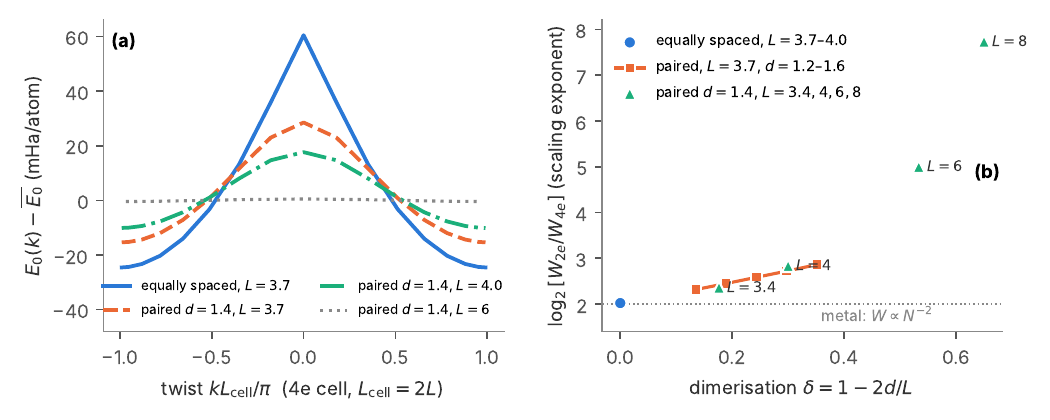}
\caption{(a) Twist dependence of the ground-state energy in the 4e cell
(relative to the twist average). (b) Exponent of the cell-size scaling of the
twist dispersion, $\log_2(W_{2e}/W_{4e})$, versus the dimerization
$\delta=1-2d/L$. Free fermions give 2; insulators an exponentially growing value.}
\label{fig:twist}
\end{figure*}

Figure~\ref{fig:twist}(a) shows $E_0(\kB)$ in the 4e cell. The equally spaced
chain at $L=3.7$ has $W=85$~mHa/atom, the paired chain 44~mHa ($d=1.4$), and for
well separated pairs ($L=6$) the dispersion is below 1~mHa. Comparing the 2e and 4e
cells gives the exponent $\log_2(W_{2e}/W_{4e})$ [Fig.~\ref{fig:twist}(b); SM, Table~S8]. For
the equally spaced chain it is $2.01\pm0.01$ at $L=3.7$, 3.8 and 4.0 --- the
free-fermion value. Pairing raises the exponent
continuously (2.3 at $d=1.6$ to 2.9 at $d=1.2$ for $L=3.7$), and for separated
pairs it reaches 5.0 ($L=6$) and 7.7 ($L=8$), the exponential decay of an
insulator. Within the cell sizes accessible here the paired chain near
$L\approx3.7$--4 is therefore in a crossover regime with a small gap, while
the equally spaced chain responds to the boundary condition like free
electrons. This is a statement about the response of small periodic cells, not
about the thermodynamic ground state. The exponent is obtained from two cell
sizes only, and a value near 2 is expected whenever the correlation length
exceeds the cell, even if the infinite chain is insulating. Indeed, Motta
\emph{et al.}~\cite{Motta2020} place the insulator--metal transition of the equally spaced
chain at a proton spacing of 1.70(5)~bohr ($L\approx3.4$), so that our lattice
constants $L=3.5$--4.0 lie on the insulating side, where the Mott gap is expected
to be small and the charge correlation length long compared with a four-atom
cell.

The curvature of $E_0(\kB)$ at its minimum (the closed-shell twist
$\kB\Lc=\pi$) gives the same information in a form familiar from Kohn's
theory~\cite{Kohn1964}. The charge stiffness of the cell is
\begin{equation}
D=\frac{\partial^2E_{\rm cell}}{\partial(\kB\Lc)^2}\bigg|_{\kB\Lc=\pi},\qquad
D_0=\frac{N}{\Lc^2},
\label{eq:D}
\end{equation}
where $E_{\rm cell}=N_pE$ is the energy of the cell and $D_0$ is the value for $N$
free electrons, whose energy $\sum_j(k_j+\kB)^2/2$ has curvature $N$ with respect to
$\kB$; $D/D_0=1$ means that the low-energy response of the cell exhausts the
$f$-sum rule, as for free electrons, and $D/D_0\to0$ characterizes an insulator. For
the equally spaced chain $D/D_0=0.99$--1.00 for
$L=3.4$--4.2 (0.98--0.99 with the larger bases of Sec.~\ref{sec:bands}), i.e.\ the
$f$-sum rule is nearly exhausted by the low-energy response of the cell. This is
the stiffness of a finite cell at one twist; it does not establish a nonzero
thermodynamic Drude weight, which requires the limit $\Lc\to\infty$. Pairing reduces it
continuously: $D/D_0=0.79$ at $L=3.7$, $d=1.4$, 0.58 at $L=4$, $d=1.3$, and
0.06 and 0.002 for separated pairs at $L=6$ and 8 (SM, Table~S12).

\subsection{Densities and pair correlation}\label{sec:dens}
\begin{figure*}[t]
\includegraphics[width=\textwidth]{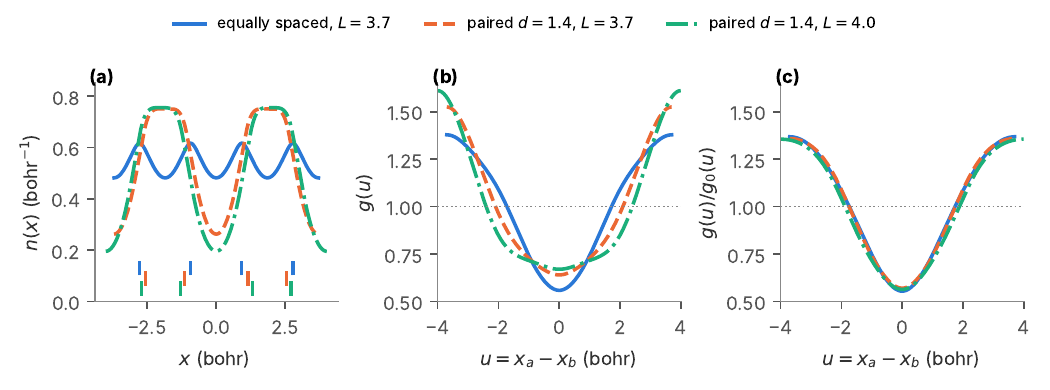}
\caption{Twist-averaged ground-state (a) density $n(x)$ in the 4e cell (ticks:
proton positions), (b) distribution $g(u)$ of electron separations along the
chain (one for uncorrelated electrons in a uniform density) and (c) $g(u)$
divided by its value $g_0(u)$ for independent electrons with the density $n(x)$.
$N_b=1150$ (equally spaced) and 920 (paired), 17 twists.}
\label{fig:obs}
\end{figure*}

Figure~\ref{fig:obs} shows the twist-averaged density and pair distribution
of the ground state. In the equally spaced chain at $L=3.7$ the density varies
only between 0.48 (bond centre) and 0.62~bohr$^{-1}$ (proton): the electrons
are nearly uniformly spread along the chain. Pairing produces a flat-topped
density of 0.75~bohr$^{-1}$ over each molecule that falls to 0.26 ($L=3.7$) and
0.20~bohr$^{-1}$ ($L=4.0$) between the molecules. The pair distribution $g(u)$
of the paired chain, Eq.~(\ref{eq:g}), mostly reflects this inhomogeneity:
$g(u)$ is the probability of finding two electrons a distance $u$ apart along the
chain, relative to uncorrelated electrons with uniform density. To separate the
effect of the density from that of correlation we divide by
\begin{equation}
g_0(u)=\frac{\Lc}{N^2}\int_0^{\Lc}n(x)\,n(x+u)\,dx,
\label{eq:g0}
\end{equation}
the same quantity for independent electrons with the actual density $n(x)$. The
ratio $g(u)/g_0(u)$ is the exchange--correlation hole: it is one for independent
electrons, and its depletion below one at small $u$ measures how strongly the
electrons avoid each other because of the Pauli principle and the Coulomb
repulsion [Fig.~\ref{fig:obs}(c); SM, Table~S13]. It is almost the same for all
geometries, with $g/g_0=0.54$--0.58 at $u=0$. Because $u$ is the separation along the chain
only (the transverse coordinates are integrated over), the hole is shallow,
and in a four-electron cell its sum rule forces $g/g_0>1$ at $u\approx\Lc/2$.
The static structure factor, available at the wave vectors $2\pi m/\Lc$ of the
cell, tells the same story (SM, Table~S14): at the smallest wave vector
$S=0.39$--0.41 for the equally spaced and 0.34--0.39 for the paired chain, and at
$2k_F$ the connected part is 0.93--0.95 and 0.85--0.93, respectively.
At this level the local correlation is nearly independent of the
geometry; what distinguishes the equally spaced and the paired chain is the
response to the boundary condition, discussed next.

\subsection{Many-body bands and the gap}\label{sec:bands}
\begin{figure*}[t]
\includegraphics[width=\textwidth]{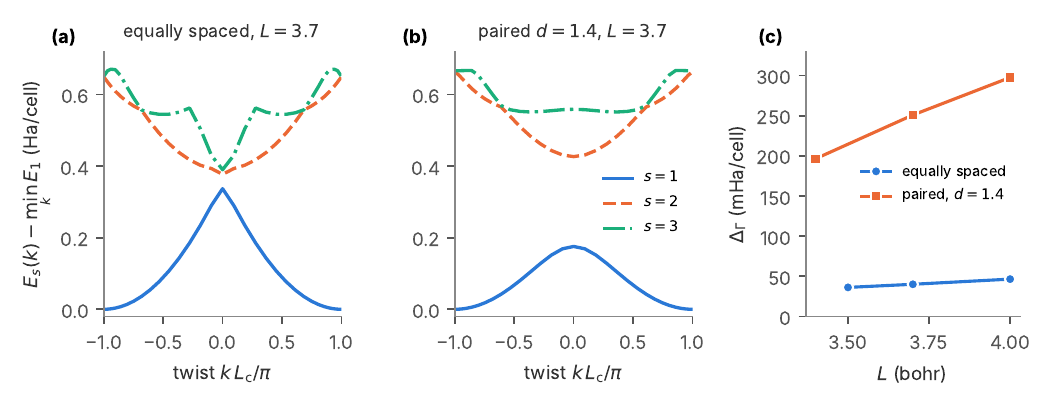}
\caption{(a), (b) Lowest singlet many-body states $E_s(\kB)$ of the 4e cell
relative to the ground-state minimum ($N_b=1450$ and 1220, 33 twists).
(c) Gap $\Delta_\Gamma=N[E_2(0)-E_1(0)]$ at $\kB=0$, where the cell samples the
Fermi wave vector, versus lattice constant.}
\label{fig:bands}
\end{figure*}

Targeting the second and third roots of the secular equation, Eq.~(\ref{eq:secular}),
instead of the lowest (150 additional functions each, optimized for the twist
average of the targeted root) gives the lowest singlet states $E_s(\kB)$ at fixed
twist (Fig.~\ref{fig:bands}; SM, Table~S15). The
ground state has its maximum at $\kB=0$, where the shell
$\pm2\pi/\Lc$ of the cell is half filled, and its minimum at the zone
boundary, where all shells are closed. At $\kB=0$ the lowest excitation
$\Delta_\Gamma=N[E_2(0)-E_1(0)]$ is the gap at the Fermi wave vector
$k_F=\pi/2a=2\pi/\Lc$ of the half-filled chain: for free electrons the
configurations with the $+2\pi/\Lc$ or the $-2\pi/\Lc$ orbital doubly occupied
are degenerate, and only a perturbation with wave vector $2k_F=4\pi/\Lc$ splits
them. In the paired chain the proton potential has this Fourier component
(the Peierls mechanism), and $\Delta_\Gamma=196$, 251 and 298~mHa per cell at
$L=3.4$, 3.7 and 4.0. The equally spaced lattice has no $4\pi/\Lc$ component,
and the splitting, $\Delta_\Gamma=36$, 40 and 47~mHa per cell at $L=3.5$, 3.7 and
4.0, comes from the electron--electron interaction alone; it grows with $L$
as the chain becomes more strongly correlated. In the equally spaced chain the
first three singlets at $\kB=0$ lie within 54~mHa per cell, while in the paired
chain the third is 0.33--0.42~Ha above the ground state. Away from $\kB=0$ the
excitations of both chains are of the order of the kinetic level spacing of
the cell (0.62--0.70~Ha at the zone boundary).

Resta's localization measure $z$, Eq.~(\ref{eq:z})~\cite{Resta1998,Resta1999}, confirms
this assignment. For free electrons the even and odd
combinations of the two doubly occupied configurations have $z=\pm\frac12$
exactly; the equally spaced chain gives $z=+0.507$ and $-0.493$ for the two
states of the $\kB=0$ doublet, i.e.\ the free-electron structure is intact
and only the energy splitting is due to correlation. In the paired chain the
ground state has $z=+0.37$ and the excited state $-0.48$ ($L=3.7$). For the
closed-shell ground state at the zone boundary free electrons give $z=0$;
the equally spaced chain has $|z|=0.022$--0.038, the paired chain 0.06, 0.12 and
0.19 at $L=3.4$, 3.7 and 4.0, growing with the dimerization as expected for
localizing electrons (twist averages: 0.08--0.10 versus 0.14--0.27). In a
four-electron cell $|z|$ is of course still far from its limiting values (0 for a
metal, 1 for an insulator).

The dynamic structure factor
\begin{equation}
S(q,\omega)=\frac1N\sum_s\Big|\Big\langle s\Big|\sum_ae^{iqx_a}\Big|1\Big\rangle\Big|^2
\delta(\omega-\omega_s),
\label{eq:sqw}
\end{equation}
with $\omega_s=E_s-E_1$, where $|1\rangle$ is the ground state and $|s\rangle$ the excited states of the cell at
the same twist, evaluated at the wave vectors $q=2\pi m/\Lc$ of the cell, shows
which of these excitations carry charge (SM, Table~S16). At $\kB=0$ the lowest excitation of the
equally spaced chain (40~mHa per cell at $L=3.7$) has no weight at any $q$
($\le5\times10^{-4}$), whereas the next one (53~mHa) carries a weight 0.19 at $q=2k_F$.
In the free-electron picture the lowest excitation connects the two
configurations with the $+k_F$ or the $-k_F$ orbital doubly occupied; it moves two
electrons by $2k_F$ each, a total momentum $4k_F=2\pi/a$, and is therefore
invisible to a one-body probe. The interaction couples these configurations
only through umklapp scattering, the process that opens the Mott gap of the
half-filled chain. The dark 40~mHa splitting is thus an umklapp-type
two-electron excitation of the four-atom cell. It is, however, a many-body
level splitting at one twist and not a determination of the thermodynamic
charge gap, which is defined through particle-number-changing energies,
$E(N+1)+E(N-1)-2E(N)$, or an appropriate thermodynamic limit of the excitation
spectrum.
The 53~mHa state, with one electron moved from $-k_F$ to $+k_F$, is the lowest
charge excitation. In the paired chain the proton potential mixes the two
configurations at the one-body level, and the Peierls-gap state carries a weight
of 0.12 at $2k_F$. For $L\ge4.8$ the order of the two equally spaced states is reversed:
the lowest excitation at $\kB=0$ is the charge-active one, with a weight that
falls from 0.14 to 0.035 as the chain is stretched to $L=7.2$. The few computed states
exhaust 13--54\% of the static $S(2k_F)$ (about 40\% near equilibrium) and at most
11\% of the $f$-sum rule; the rest lies at higher energy.

The gap $\Delta_\Gamma$ converges quickly with the basis: the ground-state
basis alone ($N_b=1150$ for the equally spaced and 920 for the paired chain) reproduces the values of the extended bases to
0.1~mHa per cell for the equally spaced chain and to 1--9~mHa for the paired
chain; higher excited states converge more slowly (SM, Sec.~S8). Only
singlet states enter here; triplets are discussed in Sec.~\ref{sec:mit}. Taken
together, the twist dispersion, $\Delta_\Gamma$ and $z$ show that the equally
spaced chain at $3.5\le L\le4$ is, on the scale of a four-atom cell, a nearly
free-electron system in which correlation splits the Fermi-level states by
40~mHa per cell, whereas pairing opens a band gap an order of magnitude larger.
The growth of this splitting with $L$ is compatible with the insulating
character found for $L\gtrsim3.4$ in Ref.~\cite{Motta2020}, but a single cell size
cannot connect it quantitatively to the thermodynamic gap. We follow the
evolution with $L$ in the next section.

\subsection{Spin correlations and the crossover to the Mott regime}\label{sec:mit}
\begin{figure*}[t]
\includegraphics[width=\textwidth]{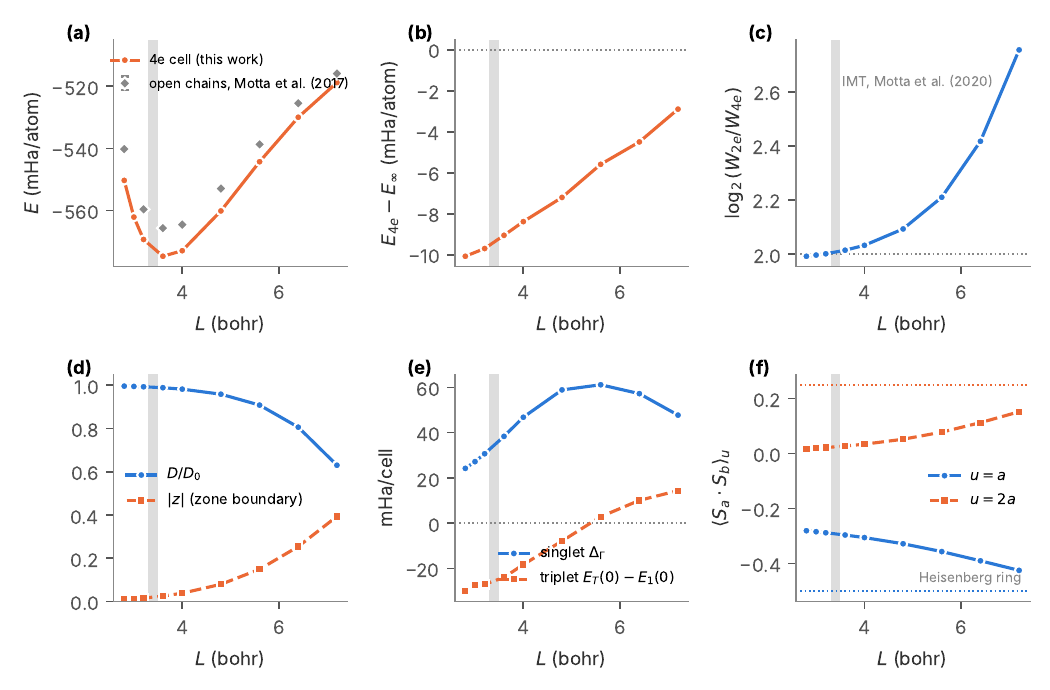}
\caption{Equally spaced chain across the insulator--metal transition (grey band:
transition of Ref.~\cite{Motta2020}). (a) Energy of the 4e cell and the open-chain
thermodynamic limit~\cite{PhysRevX.7.031059}; (b) their difference; (c) exponent of the
cell-size scaling of the twist dispersion; (d) charge stiffness and Resta's $|z|$
at the closed-shell twist; (e) lowest singlet excitation and triplet energy
relative to the singlet ground state at $\kB=0$ (per cell); (f) spin correlation
of electrons at the nearest- and next-nearest-neighbour distance; dotted: four-site
Heisenberg ring. $N_b=920$ (ground state), 33 twists.}
\label{fig:mit}
\end{figure*}

To follow the equally spaced chain through the insulator--metal transition
of Ref.~\cite{Motta2020} we repeated the 4e calculation for $L=2.8$--7.2 (proton
spacing 1.4--3.6~bohr, the grid of Ref.~\cite{PhysRevX.7.031059}) with one protocol: products
of a 12-function 2e basis, gradient growth to $N_b=920$ and one gradient
polish sweep; then 100 functions for the second singlet and 150 for the lowest
triplet ($S=1$), 33 twists. This protocol reproduces the extended bases of
Sec.~\ref{sec:eos} (at $L=4.0$: $-0.572892$ versus $-0.572930$~Ha/atom with
$N_b=1150$ and two sweeps). To measure spin correlations we use the
spin-resolved pair function
\begin{equation}
C(u)=\frac{\Lc}{N(N-1)}\Big\langle\sum_{a\ne b}\mathbf S_a\!\cdot\!\mathbf S_b\,\delta(u-x_a+x_b)\Big\rangle,
\label{eq:C}
\end{equation}
where $\mathbf S_a$ is the spin operator (spin $\frac12$) of electron $a$; it has the
normalization of $g(u)$, Eq.~(\ref{eq:g}). The ratio
$\langle\mathbf S_a\!\cdot\!\mathbf S_b\rangle_u=C(u)/g(u)$ is the average spin correlation of
two electrons a distance $u$ apart: $+\frac14$ for parallel spins, $-\frac34$ for a
singlet pair, 0 for uncorrelated spins (SM, Sec.~S9). Figure~\ref{fig:mit}
summarizes the results (SM, Tables~S17 and~S18).

The energy lies below the open-chain limit at all $L$; the difference decreases
smoothly from 10.1~mHa/atom at $L=2.8$ to 2.9~mHa/atom at $L=7.2$
[Fig.~\ref{fig:mit}(b)], as the electrons localize and the interaction with their
own images weakens. All indicators of the response change smoothly with $L$:
the twist-scaling exponent stays at $2.00\pm0.03$ up to $L=4$ and then rises to
2.09, 2.21, 2.42 and 2.76 at $L=4.8$, 5.6, 6.4 and 7.2; the charge stiffness falls
from $D/D_0=0.996$ to 0.98 ($L\le4$) and then to 0.63; $|z|$ at the closed-shell twist
grows from 0.01 to 0.04 and then to 0.39. The spin correlations evolve
continuously from those of nearly free electrons to those of a
Heisenberg ring: $\langle\mathbf S_a\!\cdot\!\mathbf S_b\rangle$ at the nearest-neighbour
distance $a$ goes from $-0.28$ to $-0.43$, and at $2a$ from $+0.02$ to $+0.15$ (the
four-site Heisenberg ring has $-1/2$ and $+1/4$). The paired chain is different: there
the correlation within a pair is strongly antiferromagnetic ($-0.40$, $-0.46$ and $-0.52$ at
$u=d$ for $L=3.4$, 3.7, 4.0) while that at $\Lc/2$ is nearly zero ($\le0.008$), the
signature of a valence-bond (dimer) state rather than of antiferromagnetic order.

The triplet confirms the picture. At $\kB=0$ the two electrons of the half-filled
$\pm2\pi/\Lc$ shell of the equally spaced chain prefer parallel spins (Hund's rule of
the open shell): the triplet lies 30~mHa per cell \emph{below} the singlet at $L=2.8$
and 18~mHa below at $L=4$. The splitting changes sign near $L\approx5.4$ and the triplet
is 10--14~mHa above the singlet for $L=6.4$--7.2, where the low-energy physics is that
of an antiferromagnetic ring. The singlet gap $\Delta_\Gamma$ grows with $L$ up to
61~mHa per cell at $L=5.6$ and then decreases as the antiferromagnetic exchange
weakens. In the paired chain both excitations are large (triplet 138--244~mHa per
cell above the singlet at $\kB=0$): spin and charge are both gapped, as in a Peierls
insulator. (Because the triplet is lower than the singlet near $\kB=0$ in the
equally spaced chain, the true twist-averaged ground state is slightly lower than
the singlet average; the correction is below 0.3~mHa/atom.)

Within a four-atom cell nothing marks the transition at $L\approx3.4$: the equally
spaced chain responds like free electrons up to $L\approx4$ and crosses over to
Heisenberg-like behaviour between $L\approx4.8$ and 7. This is consistent with
Ref.~\cite{Motta2020} if the Mott gap near the transition is small and the charge
correlation length there exceeds the cell length, $\Lc\approx7$~bohr. The
main lesson is a finite-size one: small-cell electronic observables (twist
dispersion, stiffness, $z$, excitation spectrum) can appear metallic well inside
a regime identified as insulating by larger-system calculations; locating the
transition requires larger cells.

\subsection{Momentum distribution and natural occupations}\label{sec:mom}
The one-body density matrix along the chain, with the transverse coordinates
traced, is also obtained in closed form (SM, Sec.~S9): for the electron whose
momentum is measured, the Bloch sum turns the cell integrals into full-line
Fourier transforms, and the other electrons unfold into a sum over their
relative images. At twist $\kB$ it gives the momentum distribution $n_\kB(p)$ on
$p=\kB+2\pi j/\Lc$; twist averaging fills the momentum axis. The sum rule
$\sum_jn_\kB(p_j)=N$ holds to $2\times10^{-6}$ relative (plane waves $|j|\le24$) and a brute-force grid integration of a
two-electron case reproduces the matrix elements to $2\times10^{-13}$.

\begin{figure*}[t]
\includegraphics[width=\textwidth]{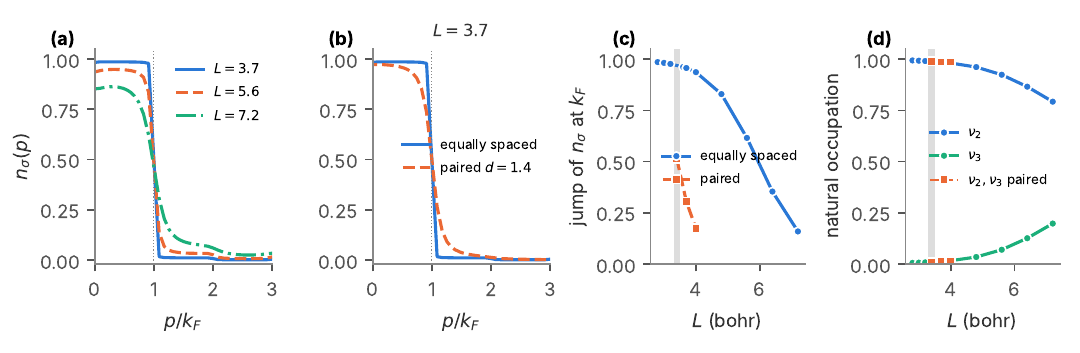}
\caption{(a), (b) Twist-averaged momentum distribution per spin along the chain
(4e cell, $N_b=920$ or 1150, 17 twists). (c) Discontinuity of $n_\sigma(p)$ at
$k_F=2\pi/\Lc$ (linear extrapolation of the three nearest points from each side).
(d) Second and third longitudinal natural occupations per spin (twist average
over $\kB\ne0$). Grey band: transition of Ref.~\cite{Motta2020}.}
\label{fig:mom}
\end{figure*}

For the equally spaced chain at $L\le4$ the momentum distribution per spin is
almost a perfect Fermi step [Fig.~\ref{fig:mom}(a)]: $n_\sigma=0.98$ below $k_F$ and 0.02
above, with a discontinuity of 0.94--0.99 at $k_F$. Stretching the chain smooths
it, and the discontinuity falls to 0.83, 0.62, 0.35 and 0.16 at $L=4.8$, 5.6, 6.4 and
7.2 [Fig.~\ref{fig:mom}(c)]. In the paired chain the $2k_F$ component of the proton
potential mixes the $\pm k_F$ states, and the discontinuity is 0.51, 0.30 and 0.17 at
$L=3.4$, 3.7 and 4.0. This discontinuity is a property of the finite twisted
cell (the ground state changes character at $\kB=0$); in an infinite
one-dimensional system a Luttinger liquid has no discontinuity, so it is not a
quasiparticle weight of the infinite chain.

The natural occupations separate the two insulating mechanisms that the
momentum distribution alone does not. Diagonalizing the longitudinal density
matrix in each lattice-momentum block (plane waves coupled by the reciprocal
vectors of the proton lattice) gives occupations per spin
$\nu_1\ge\nu_2\ge\nu_3\ge\dots$ [Fig.~\ref{fig:mom}(d); SM, Table~S19]. In the
paired chain they are nearly idempotent, $\nu_2=0.985$--0.989 and $\nu_3=0.010$--0.012,
although $n(p)$ is smooth: it is a band (Peierls) insulator whose natural
orbitals are the bonding Bloch orbitals of the pairs. The equally spaced chain
is nearly idempotent for $L\le4$ ($\nu_2\ge0.98$) but its occupations become
fractional on stretching, $\nu_2=0.92$, 0.87, 0.79 and $\nu_3=0.07$, 0.13, 0.20 at
$L=5.6$, 6.4 and 7.2, the signature of strong correlation that natural
occupations also show in the Mott regime of Ref.~\cite{Motta2020}. (The occupations
are those of the longitudinal density matrix, with the transverse coordinates
traced; for this chain the occupied orbitals are $\sigma$-like.) As for the
other indicators, nothing marks $L\approx3.4$ in a four-atom cell; the change sets
in for $L\gtrsim4.5$.

\section{Conclusions}
Twisted Bloch sums of explicitly correlated Gaussians, combined with an
exact neutral-cell Coulomb sum and a learning-assisted, gradient-based
optimization, give variational energies of periodic Coulomb systems with
two, four and six electrons per cell, converged to sub-millihartree accuracy
within the periodic model defined by the cell. The optimization combines the
stochastic variational method with exact gradients (L-BFGS) and with
machine-learning elements introduced in this work: learned proposal distributions, transfer of optimized functions from
smaller to larger cells, and multi-fidelity pre-screening of candidates. Because
every function is still accepted on the exact energy, these elements speed up the
optimization without compromising the variational bound; they are most effective
where they supply information that random sampling lacks, such as the structure
learned in a smaller cell, while gradient optimization determines the final
accuracy of large bases. For the
hydrogen chain the method exposes a finite-size artefact of the smallest
cell, quantifies it ($0.33/L^3$ for separated molecules, derived from the
dipole fluctuations and intramolecular correlation of the molecule;
3--7~mHa per atom for
the equally spaced chain), and shows that its removal shifts the equilibrium
lattice constant to 3.66~bohr and strengthens the pairing instability. The
scaling of the twist dispersion with cell size and the charge stiffness
distinguish free-electron-like and insulating response of small cells, and excited
states at fixed twist resolve the splitting of the Fermi-level states: 40~mHa
per cell, caused by correlation alone and carried by a dark umklapp-type
excitation, in the equally spaced chain at $L=3.7$, and a bright Peierls gap of
0.2--0.3~Ha in the paired chain. Over $L=2.8$--7.2 the equally spaced chain crosses
over smoothly from free-electron-like to Heisenberg-like behaviour, seen also in the momentum distribution, whose Fermi
step smooths out, and in the natural occupations, which become fractional; the
paired chain, in contrast, has nearly idempotent occupations, as a band
insulator. The
transition itself, at $L\approx3.4$ according to Ref.~\cite{Motta2020}, leaves no mark
in a four-atom cell. Small-cell observables can thus appear metallic well inside
a regime that is insulating in the thermodynamic limit, and they should not be
read as evidence for a metallic ground state of the infinite chain. A result with
consequences beyond the present method concerns the protons: in the compressed
chain the barrier between the two dimerization patterns (0.5--7~mHa/atom) is
comparable to the zero-point energy of the pairing mode. Within an
independent-pair approximation, proton zero-point motion in the computed
double-well potential produces a probability distribution peaked near equal
spacing for $L\lesssim3.5$ (hydrogen), less so for deuterium. The protons are
treated as classical point charges in all calculations of the chain so far,
including the electronic-structure calculations of this work; for the
compressed chain this is an approximation that can change the qualitative
picture, and a treatment of electrons and protons on equal footing, which ECGs
allow, is the subject of future work. The main
limitation is the cell size: the four-atom energy of the equally spaced chain
is 7--9~mHa/atom below the open-chain thermodynamic
limit~\cite{PhysRevX.7.031059} near equilibrium, although the equilibrium spacing
agrees to 0.03~bohr. For the stretched chain, six-atom cells remove most of the
discrepancy, and the trend from four to six atoms is consistent with relatively
rapid convergence with cell size, as expected for an insulator (effective
exponents 2--5, from two cell sizes); establishing the convergence near
equilibrium requires larger cells. Larger cells require basis functions with
more electrons, whose matrix elements grow factorially with the number of
permutations; symmetry-adapted bases and permutation screening are the
natural next steps.

\begin{acknowledgments}
This work was supported by the National Science Foundation (NSF) under
Grants No.~DMR-2217759 and No.~DMR-2244050.
\end{acknowledgments}

\section*{Data availability}
All data and code are available at \url{https://github.com/kvvandy/tddft} (SM, Sec.~S10).

\end{document}